\documentclass[prx,twocolumn, amsmath,amssymb,superscriptaddress]{revtex4-2}
\usepackage{bm}
\usepackage{graphicx}
\usepackage{amssymb}
\usepackage{epstopdf}
\usepackage[normalem]{ulem}
\usepackage{cancel}
\usepackage{makecell}
\usepackage{bbold}
\usepackage{soul}
\usepackage{tikz}
\usetikzlibrary{babel,cd}
\usepackage[dvipsnames]{xcolor}

\begin{document}
\title{Active dynamics of three-dimensional polar topological defects}
\author{Guillaume Salbreux}
\email{guillaume.salbreux@unige.ch}
\affiliation{University of Geneva, Quai Ernest Ansermet 30, 1205 Gen\`eve, Switzerland}
\author{Jean-Fran\c{c}ois Joanny}
\email{jean-francois.joanny@college-de-france.fr}
\affiliation{Coll\`ege de France, 11 place Marcelin-Berthelot, 75005 Paris, France}
\affiliation{Mati\`ere molle et biophysique, Paris 75231, France}
\affiliation{Institut Curie, Universit\'e Paris Sciences
et Lettres, Physique des Cellules et Cancer, Paris Cedex 05 74248, France}
\date{\today}

\begin{abstract}
We study the dynamics of a three dimensional passive and active polar point defect. Radially uniform passive defects of charge $+1$ or $-1$ minimizing the one-constant Frank distortion energy can be mapped to M\"obius transformations. Up to solid rotations, a degenerate family of defects with three degrees of freedom, corresponding to affine M\"obius transformations with real constant coefficient, completely describes the structure of passive defects. We study the symmetries and induced surface defects of this family of polar point defects. We then investigate defect selection induced within this space by anisotropic Frank constants. We then consider the dynamics of a three-dimensional point defect within an incompressible active polar fluid, in the limit of low activity. We show that activity and flow-coupling lead to defect selection and limit cycles within the degenerate space of M\"obius transformations.
\end{abstract}

\maketitle

\section{Introduction}

The topological texture of ordered phases is patterned by topological 
defects, which are the fingerprints of the underlying symmetry of the 
phase. For a given phase and a given space dimension, topology allows for a 
systematic classification of the possible defects by studying the mappings 
between the physical space and the space spanned by the order parameter.  

For nematic or polar nematic liquids, the order parameter is a director or 
a vector respectively, measuring the orientation of the components, and the topological 
defects called disclinations are points in 2 dimensions and lines or points in 3 dimensions \cite{mermin1979topological, kleman2006topological}. 
Point-like disclinations are characterized by a topological charge. In two dimensions, charges in a 
nematic liquid crystal are both half-integer and integer disclinations, 
while  polar liquid crystals only have integer defects. The nature of the 
defects allows for an identification of the nature of the phase. The defects also control the transition between ordered 
and disordered phases  \cite{kosterlitz1973ordering}. In three dimensions, the charge is an integer.

The topology of the defects in active liquid crystals is the same as that of their passive counterparts. However the gradient of orientation of 
the order parameter is very strong in the region of the defect and creates 
a spontaneous flow of the fluid \cite{brezin2022spontaneous, ronning2023spontaneous} that can lead to a spontaneous motion of 
the defects. In two dimensional active nematics, disclinations of charge 
$+1/2$ are polar 
and the active flow drives a spontaneous motion of the defect by two 
vortices of opposite orientations \cite{giomi2014defect, brezin2022spontaneous}. The defects of charge $-1/2$ and their associated 
flow field have a symmetry of order 3 
and are not polar, they diffuse in the fluid.  
Both for active nematic and polar liquid crystals in two dimensions there 
is a one dimensional family of $+1$ defects including asters, vortices and 
spirals \cite{kruse2004asters}. Using similar symmetry arguments, spiral defects 
must rotate. The activity also selects a particular spiral by fixing the 
angle between the radial direction and the orientation of the order 
parameter \cite{kruse2004asters}. 

Defects in active and polar nematics in two dimensions have been 
extensively studied because of their applications in biology \cite{saw2017topological, kawaguchi2017topological, duclos2017topological, doostmohammadi2022physics}: the $+1/2$  
disclinations have been shown to be organizing centers for several 
 processes in biology such as cell extrusion or apoptosis or the 
bending of epithelia during development; $+1$ defects also act as organizing 
centers in organisms like Hydra for the regulation of differentiation and 
morphogenesis \cite{maroudas2021topological}.

Active defects in 3 dimensions have been far less studied. An example is 
the work of  Duclos et al. that studies the complex dynamics of disclination 
loops in the model system of microtubules and molecular motors \cite{duclos2020topological}.
In active nematics, active flows generated by such nematic defect loops and the resulting self-propulsion, rotation and shape deformations of the loops have been investigated theoretically \cite{binysh2020three, houston2022defect}. 
During the development of the mouse 
epiblast, it has been recently proposed that three-dimensional $+1$ point-like defects act as sites of lumen nucleation \cite{guruciaga2026boundary}. 
Radial asters of microtubules nucleated from the centrosomes with plus-ends radiating outwards could also be seen as $+1$ polar point-like topological defects \cite{ishihara2014microtubule, wu2017microtubule, roostalu2018determinants}.

In this paper, we study systematically hedgehog defects of charge $+1$ in three 
dimensions. We use stereographic projections of both a sphere in the real 
space and of the 2 dimensional sphere spanned by the order parameter and in 
these two planes we use a complex representation where the defect is represented by a M\"obius transformation. There 
exists a 6 dimensional family of hedgehog 
defects all having the same lowest energy, which we decompose into rotations with 3 degrees of freedom and 3 parameters characterizing the defect texture. We find how the anisotropy of the Frank constants induces defect selection in that space.  In an active system, we first 
calculate explicitly the flow field around these defects and the induced 
deformation of the defects. By projecting the dynamics on the space of 
minimal energy of passive defects, we determine the defects that are fixed 
points of the dynamics and identify limit cycles. We find only a limited number of stable defect structures 
depending on the parameters of the active polar liquid (active stress and 
flow alignment parameter).

\section{Passive defects}
\begin{figure}
\includegraphics[width=1.0\columnwidth]{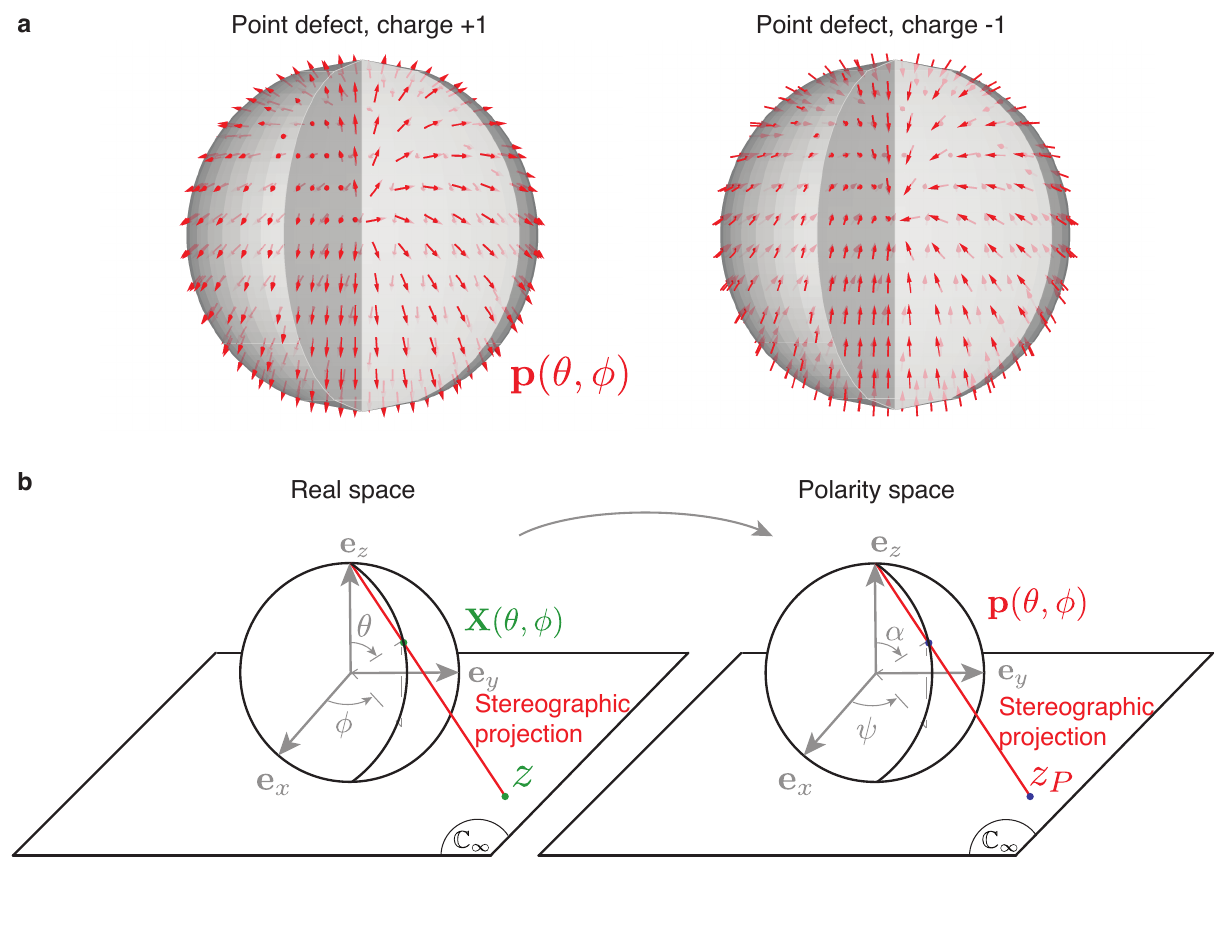}
\caption{\label{fig_1} {\bf a}. Examples of polar fields with point defects (at the center of the sphere) of 
topological charge $+1$ and $-1$. {\bf b}. Schematic of stereographic projections of real space positions and polarity 
vectors. Through stereographic projections, the three-dimensional polar field $\mathbf{p}(\theta,\phi)$ maps to a 
complex function $z_P(z)$ from $\mathbb{C}_{\infty}$ to $\mathbb{C}_{\infty}$. }
\end{figure}

We consider a polar vector field $\mathbf{p}$ with modulus $|\mathbf{p}|=1$ (Fig. \ref{fig_1}a). The passive 
behavior of the defect is described by the elastic Frank free energy \cite{frank1958liquid, degennes1993physics}:
\begin{align}
\label{eq:free_energy}
F=\int dV\left[\frac{K_1}{2}  (\partial_{\alpha} p_{\alpha})^2+ \frac{K_2}{2}  \left(\mathbf{p}\cdot 
(\boldsymbol{\nabla}\times \mathbf{p}) \right)^2\hspace{2cm}\right.\nonumber\\
\left.+ \frac{K_3  }{2} \left(\mathbf{p}\times (\boldsymbol{\nabla}\times \mathbf{p})\right)^2 - \frac{K_{24}}{2} ((\partial_{\alpha}p_{\alpha})^2-(\partial_{\alpha} p_{\beta})( \partial_{\beta} p_{\alpha}))\right]~,
\end{align}
with $K_1$, $K_2$, $K_3$, $K_{24}$ the constants associated to splay, twist, bend and saddle-splay deformations. We use spherical coordinates $r$, $\theta$, $\phi$ such 
that the position of a point in space is given by
\begin{align}
\label{eq:spherical_coordinates}
\mathbf{X}(r,\theta,\phi)= r\sin \theta \cos\phi \mathbf{e}_x +r \sin\theta \sin\phi \mathbf{e}_{y} + r\cos\theta 
\mathbf{e}_{z}~,
\end{align}
where $(\mathbf{e}_x$, $\mathbf{e}_y$, $\mathbf{e}_z)$ is the cartesian basis. In order to obtain the 
possible defect patterns, we look for the polarity fields which minimize the energy $F$. 

As the coordinates $r$, $\theta$, $\phi$ vary, the field $\mathbf{p}$ spans the unit sphere in the polarity space 
$p_x$, $p_y$, $p_z$. The topological charge $q$ of the domain enclosed by a 
sphere of arbitrary radius counts the number of times that the vector {\bf p} spans the sphere surface while the 
coordinates $\theta$, $\phi$ are moving on the unit sphere in real space. It is given by \cite{kleman2006topological} (Fig. \ref{fig_1}b):
\begin{align}
\label{eq:charge_definition}
q=\frac{1}{4\pi}\int d\theta d\phi \mathbf{p}\cdot(\partial_{\theta} \mathbf{p} \times \partial_{\phi} \mathbf{p})~.
\end{align}
The outward radial hedgehog defect $\mathbf{p}=\mathbf{e}_r$ is isotropic and has charge $+1$. Reversing the polarity 
field, $\mathbf{p}\leftrightarrow -\mathbf{p}$, reverses the charge. Therefore, the inward radial hedgehog defect 
$\mathbf{p}=-\mathbf{e}_r$ has charge $-1$. Both are minima of the energy $F$ in the one-constant approximation \cite{lubensky1998topological, kleman2006topological}. 

To identify other possible defects, we use the spherical coordinates in the polarity space $\alpha(x,y,z)$  and 
$\psi(x,y,z)$ (Fig. \ref{fig_1}b):
\begin{align}
\label{eq:def_angles_p}
\mathbf{p}= \sin \alpha \cos\psi  \mathbf{e}_x+ \sin\alpha \sin\psi \ \mathbf{e}_{y} + \cos\alpha \mathbf{e}_{z}~.
\end{align}
Comparing with Eq. \ref{eq:spherical_coordinates} shows that $\alpha$, $\psi$ correspond to the polar and azimuthal angles in the polarity space.  
As a method to identify defects of charge $+1$ and $-1$ that minimize 
the energy $F$ in the one-constant approximation, we use  stereographic projections \cite{needham1997visual} (Appendix \ref{app:stereographic_projections}), both for the unit sphere in real space towards the two-dimensional 
complex plane (with complex coordinate $z$), and for the polarity vectors in the $\mathbf{p}$-space towards the complex plane, with complex coordinate   
$z_P$ (Fig. \ref{fig_1}b) \cite{doring1968point}. The rules of the stereographic projection for the two sets of angles ($\theta$, 
$\phi$) and ($\alpha$, $\psi$) towards the complex numbers $z$ and $z_P$ are:
\begin{align}
\theta,\phi\rightarrow z= \cot\frac{\theta}{2} e^{i\phi}~,\label{eq:stereographic_proj_x}\\
\alpha, \psi \rightarrow z_P= \cot\frac{\alpha}{2} e^{i\psi}~.\label{eq:stereographic_proj_p}
\end{align}
\begin{figure*}
\includegraphics[width=2.0\columnwidth]{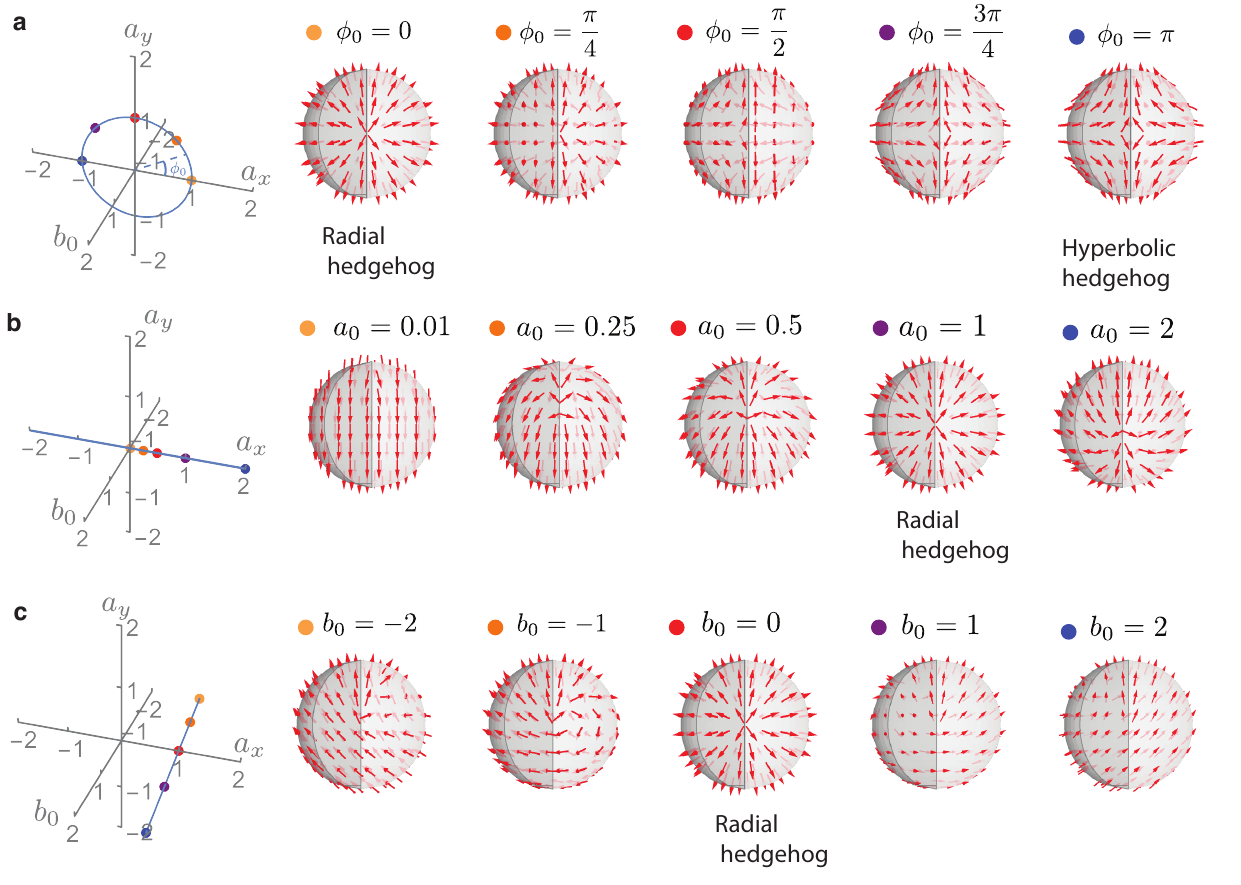}
\caption{\label{fig_2} Examples of defects described by the affine M\"obius transformation with real constant 
coefficients. {\bf a}. Polar fields with $a_0=1$, $b_0=0$ and varying values of $\phi_0$ ($a_x=a_0\cos\phi_0$, 
$a_y=a_0\sin\phi_0$). {\bf b}. Example of ``fountain" defects. Shown polar fields are for $\phi_0=0$, $b_0=0$ and varying values of $a_0$. 
{\bf c}. Polar fields with $\phi_0=0$, $a_0=1$ and varying values of $b_0$.}
\end{figure*}
We now consider the one-constant approximation where $K_1=K_2=K_3=K_{24}=K$.  The Frank free energy and the topological charge of a defect contained within a sphere of radius $R$ can then be 
expressed in terms of the function $z_P(r,z)$, where $r$ is the distance from the center of the defect (Appendix \ref{free_energy_stereographic_projection_one_constant_approximation}):
\begin{align}
\label{eq:F_complex}
F=&4 K \int_0^R dr \int_{\mathbb{C}_{\infty}} dS \frac{1}{(1+|z_P|^2)^2}\left[\frac{2 r^2}{(1+|z|^2)^2} |\partial_r z_P|^2\right.\nonumber\\
&\left.+|\partial_z z_P |^2+ |\partial_{\bar{z} }z_P|^2\right]~,
\end{align}
and the topological charge of the defect $q$ is:
\begin{align}
q
=&\frac{1}{\pi} \int dS  \frac{ ( \partial_z z_P)( \partial_{\bar{z}} \bar{z}_P) - (\partial_z \bar{z}_P)( 
\partial_{\bar{z}} z_P)}{(1+|z_P|^2)^2} \label{defect_order}~,
\end{align}
where  $\partial_z$, $\partial_{\bar{z}}$ denote the Wirtinger derivatives \cite{kreutz2009complex}.

Pinning the defect at the origin and taking a fixed, positive value of the charge $q$, the energy is minimized by $\partial_r z_P=\partial_{\bar{z}} z_P=0$ (Appendix \ref{free_energy_stereographic_projection_one_constant_approximation}). We pin the defect by introducing a small inclusion at the center of the defect of size $R_c$, with free boundary condition at its surface. Therefore $z_P$ does not depend on $r$ and is a holomorphic function of $z$.

Defects of topological charge $+1$ are then parametrized by 
the M\"obius transformations $\mathcal{M}$ \cite{doring1968point, belavin1975metastable, needham1997visual, speight2003l2}:
\begin{align}
\label{eq:Moebius}
\mathcal{M}: z_P=\frac{a z+b}{c z+d},~ ad-bc \neq 0~,
\end{align}
with $a$, $b$, $c$, $d$ four complex numbers (Appendix \ref{sec_appendix:General_moebius_transformations}). M\"obius transformations are bijective holomorphic function from 
$\mathbb{C}_{\infty}$ to $\mathbb{C}_{\infty}$, where $\mathbb{C}_{\infty}$ is the one-point compactification of the 
complex plane which is the appropriate mathematical structure following the stereographic projection. They are 
also bijective holomorphic maps from the Riemann sphere to the Riemann sphere. One can check directly by injecting 
Eq. \ref{eq:Moebius} in Eq. \ref{defect_order} that the topological charge is indeed $+1$. Defects of charge $-1$ are 
described by anti-holomorphic functions $z_P=(a\bar{z}+b)/(c\bar{z}+d)$. These solutions lead to the same energy
for all defects of charge $\pm1$, $F=4\pi K R$ for a ball of radius $R$ enclosing the defect.

 The M\"obius transformations define a family of defects with $6$ real degrees of freedom, as division by a scalar complex number of 
 the numerator and denominator leaves the transformation unchanged. This generally allows to impose the constraint $ad-bc=1$ \cite{needham1997visual}. 
 Here we choose instead for convenience to impose $d=1$, and the case $d=0$ is obtained in  the limit where $a$, $b$, $c$ go to infinity.
 This family can be generated by solid 
 rotations of polar fields associated to the subset of affine M\"obius transformations with real constant coefficients, 
 $\tilde{\mathcal{M}}$, with three real degrees of freedom:
\begin{align}
\label{eq:Moebius_subset}
\tilde{\mathcal{M}}: z_P=a z + b_0, a=a_0 e^{i\phi_0}~,
\end{align}
with $a_0> 0$, $\phi_0$ and $b_0$ three real parameters (Appendix \ref{subsec:mapping_by_rotations}). 
Since $z\rightarrow \infty$ maps to $z_P\rightarrow \infty$, defects represented by $\tilde{\mathcal{M}}$ have polarity vectors pointing vertically upwards at the north pole.
Because solid rotations  have three real degrees of 
freedom, one indeed recovers the 6 remaining degrees of freedom in total from the combination of a selection of $a_0$, $\phi_0$, 
$b_0$ and, for instance, three Euler angles.  We refer to $a_0$, $\phi_0$, $b_0$ as the parameters characterizing the 
pattern of the defect, while the three Euler angles define its orientation. 

Rotation by $\pi$ of the system 
around the axis $\mathbf{e}_z$ sends a defect $(a,b_0)$ to a defect $(a,-b_0)$ (Appendix 
\ref{app:subsubsec:unique_representative}), so the condition $b_0\geq 0$ can be further imposed without loss of 
generality. Additionally, there always exists a solid rotation which sends a defect $(a,b_0)$ to a defect $(1/a, b_0/a_0)$ (Appendix \ref{app:subsubsec:unique_representative}), so that one can further 
impose $a_0\leq 1$.
Each defect pattern corresponds then to a unique M\"obius transformation (Appendix \ref{app:subsubsec:unique_representative}) for which the parameters  
$(a_x, 
a_y, b_0)$ are varied within a semi-infinite cylinder (with the additional constraint that for $a_0=1$, 
$0\leq \phi_0\leq \pi$). Two defects are in the same 
equivalence class (same pattern) if they can be transformed into one  another by a solid rotation. We note that in addition, the mirror reflection with respect to the $\mathbf{e}_x$, $\mathbf{e}_z$ plane relates defects with $\phi_0 \leftrightarrow -\phi_0$ (Appendix \ref{app:mirror_symmetry_relation}). As a result, defects with $\phi_0=0$ or $\phi_0=\pi$ possess this mirror symmetry.

\begin{figure}
\includegraphics[width=1.0\columnwidth]{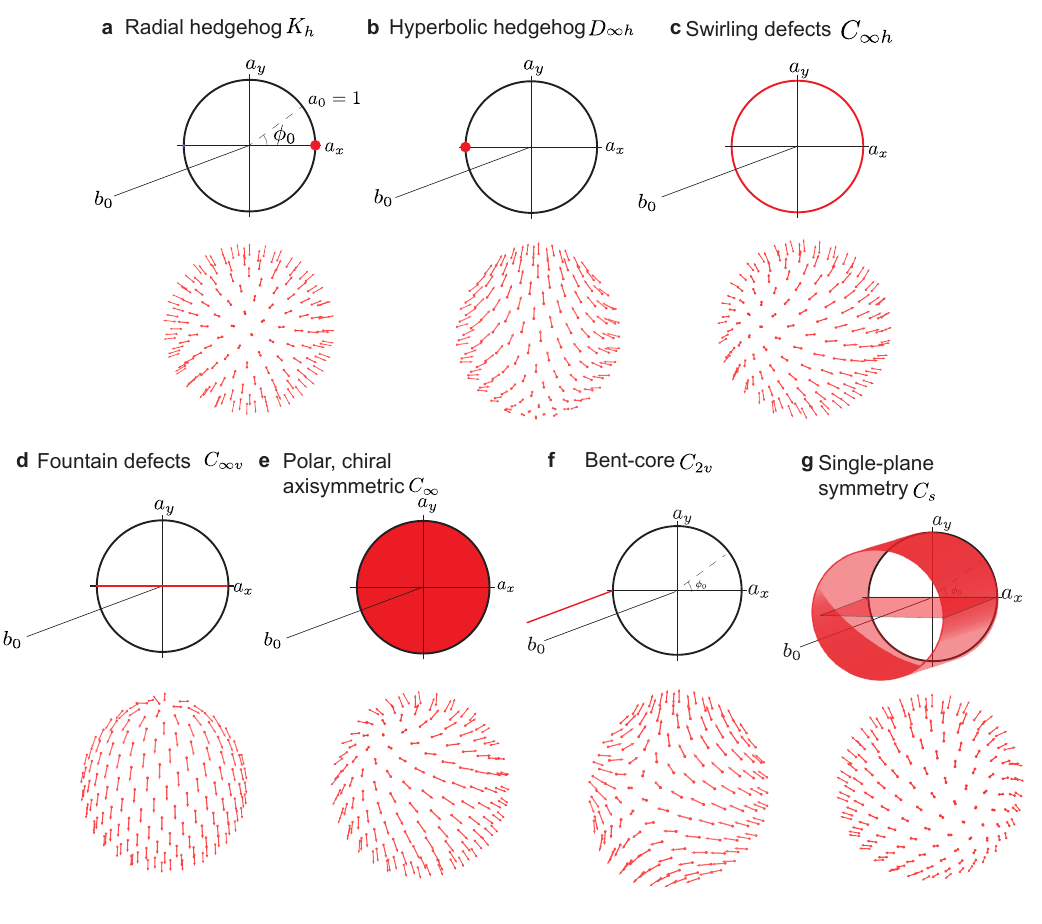}
\caption{\label{fig_defects_categories} a-g. Subsets of defects with special symmetries. Red regions indicate subspaces of parameters $a$, $b_0$ where defects have symmetry properties indicated by the Schoenflies notation. Illustrative examples of polarity fields on a sphere are shown for each category. Parameters for illustrative examples:  c. $a_0=1$, $\phi_0=\pi/4$, $b_0=0$. d.  $a_0=0.1$, $\phi_0=0$, $b_0=0$. e. $a_0=0.5$, $\phi_0=\pi/4$, $b_0=0$. f. $a_0=1$, $\phi_0=\pi$, $b_0=1$. g. $a_0=1$, $\phi_0=0$, $b_0=1$. }
\end{figure}

We now discuss the pattern of the family of polar vector fields $\mathbf{p}(\mathbf{X}, a_0,\phi_0, b_0)$ (Figs. \ref{fig_2}, \ref{fig_defects_categories}, Appendix \ref{sec:C3}). First, we define the net polarity of  a given defect as :
\begin{align}
\label{eq:net_polarity}
\mathbf{P}=\frac{1}{4\pi} \int_{\mathcal{S}}\mathbf{p}~ d\Omega~ ,
\end{align}
where the integral is taken on the unit sphere $\mathcal{S}$ centered around the defect, and $d\Omega=\sin\theta d\theta d \phi$. The net polarity $\mathbf{P}$ is independent of $\phi_0$ and it belongs to the plane $(\mathbf{e}_x, \mathbf{e}_z)$ ($P_y=0$). The net polarity vanishes on the circle $b_0=0$ and $a_0=1$. It is a unit vector both for $a_0\rightarrow 0$ and $b_0\rightarrow \infty$, where the vector field converges to a uniform distribution. Its orientation is determined by the ratio $P_z/P_x=( a_0^2 + b_0^2-1)/(2 b_0)$.

We then classify the defects pattern according to their point-group symmetries, denoted using the Schoenflies notation (Fig. \ref{fig_defects_categories}). Defects with $b_0=0$ are axisymmetric around the axis $\mathbf{e}_z$. 
The 
case $a_0=1$, $\phi_0=b_0=0$ corresponds to the outward hedgehog defect which is isotropic (Fig. \ref{fig_defects_categories}a), while the case $a_0=1$, $\phi_0=\pi$ and 
$b_0=0$ corresponds to the outward hyperbolic hedgehog defect, which has the symmetry of a uniaxial nematic (Fig. \ref{fig_defects_categories}b). We name ``swirling defects" defects with $b_0=0$ and $a_0=1$, which have the symmetry  of a pseudovector (Fig. \ref{fig_defects_categories}c).  The polar vector field of swirling defects 
is obtained, starting from the hedgehog defect, by local rotation of each polarity vector $\mathbf{p}$ by an angle 
$\phi_0$ around the axis $\mathbf{e}_z$. These vector fields are invariant by mirror reflection with respect to the $(x,y)$ plane and they have an inversion center (Appendix \ref{app:mirror_symmetry_relation},\ref{app:improper_rotations}). 
For $b_0=0$ and $a_0<1$, the mirror reflection with respect to the $(x,y)$ plane is broken. 
We name the family $b_0=0$, $a_y=0$, $a_0<1$
``fountain defects", (Fig. \ref{fig_2}b, \ref{fig_defects_categories}d): they are axisymmetric and invariant under mirror reflection with respect to planes containing the $\mathbf{e}_z$ axis. These defects have the symmetry properties of a polar vector.

For $b_0=0$, $a_y \neq 0$, $a_0<1$, the defects are axisymmetric and break chiral symmetry (Fig. \ref{fig_defects_categories}e).  For $a=-1$, $b_0\neq 0$, defects are invariant by rotation of $\pi$ around an axis contained in the plane $\mathbf{e}_x$, $\mathbf{e}_z$, and have two mirror symmetry planes, they belong to the ``bent-core" symmetry group (Fig. \ref{fig_defects_categories}f). Defects with $b_0\neq 0$, $a\neq -1$ and either $a_0=1$ or $a_y=0$ possess a single mirror symmetry plane and are achiral (Fig. \ref{fig_defects_categories}g).

Combining all these observations, we find that defect patterns fall within $8$ symmetry classes: $7$ have non-trivial symmetry point groups and occupy lower-dimensional subsets of the $(a,b_0)$ parameter space (Fig. \ref{fig_defects_categories}, Appendix \ref{app:Axisymmetric_defects}-\ref{app:improper_rotations}), and the generic class with trivial point group $C_1$ fills their complement.

For $a_0/(1+b_0^2)\ll 1$, the field is uniform nearly everywhere with an orientation $\mathbf{p}_{\infty}=(2b_0,0,b_0^2-1)/(1+b_0^2)$, 
(equal to $-\mathbf{e}_z$ for $b_0=0$), except in a conical tube near the north pole where the field flips rapidly towards 
$\mathbf{p}=-\mathbf{p}_{\infty}$ on a region of size $\sim a_0/(1+b_0^2)$ (Appendix \ref{sec:C3}). 

\begin{figure}
\includegraphics[width=1.0\columnwidth]{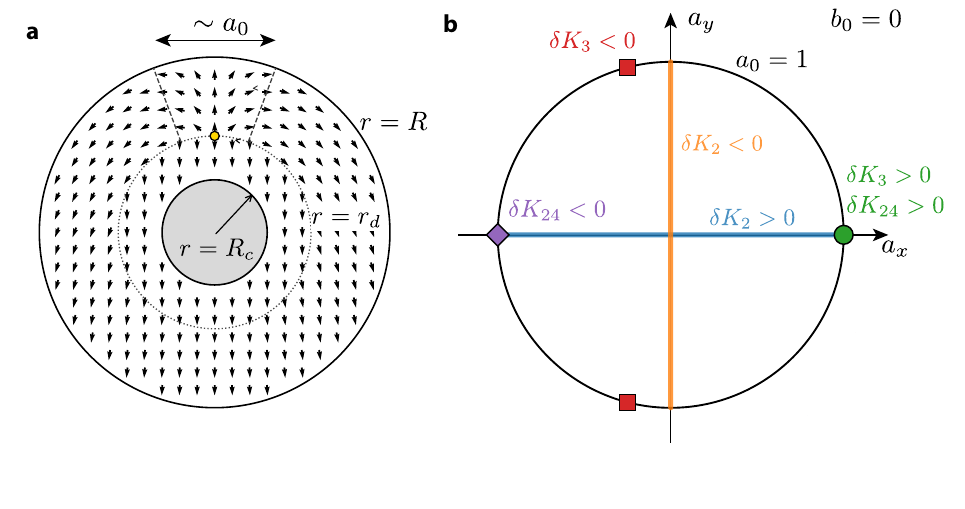}
\caption{\label{fig_defect_expulsion}{\bf a}. Schematic of route for defect expulsion  at $a_0\rightarrow 0$. The yellow dot indicates the position of the topological defect.  {\bf b}. Position of selected defects in the $a$, $b_0$ space after introducing anisotropy of Frank elastic constants.}
\end{figure}

This limit provides a route for defect expulsion, which we discuss here for the case $b_0=0$, $a_0\rightarrow 0$ (Fig. \ref{fig_defect_expulsion}a). In the limit $a_0\rightarrow 0$ and with free boundary conditions, a point defect can enter the domain $R_c<r<R$, corresponding to a solution that is not continuous and is not described by a M\"obius transformation. The motion of this defect from the inner to the outer surface leads to disappearance of the topological charge. This can be seen by constructing a solution for the field $\mathbf{p}_d$ as follows: $\mathbf{p}_d$ corresponds to a M\"obius transformation with $b_0=0$, $a_0\ll 1$ within $r_d<r<R$ and $\mathbf{p}_d=-\mathbf{e}_z$ within $R_c<r<r_d$. The energy of this configuration is of order $F_d=4\pi K (R-r_d) +\beta 4\pi K a_0 r_d $ with $\beta$ a numerical coefficient. Here the first contribution comes from the $r$-invariant M\"obius field at $r>r_d$, and the second contribution comes from the cost of connecting the two solutions at $r=r_d$ (away from the conical tube, the field is continuous). This cost corresponds to the energy of a point defect of size $a_0 r_d$. Overall, an increasing value of $r_d$ becomes favourable for $a_0$ sufficiently small.

This reasoning further implies that in the presence of noise, diffusion of the polar field within the degenerate space of M\"obius transformations eventually leads to charge disappearance (with free boundary conditions). Some of the defect selection mechanisms described below in this manuscript can prevent this disappearance by keeping the system away from the limit $a_0/(1+b_0^2) \ll 1$. 

\begin{figure}
\includegraphics[width=0.95\columnwidth]{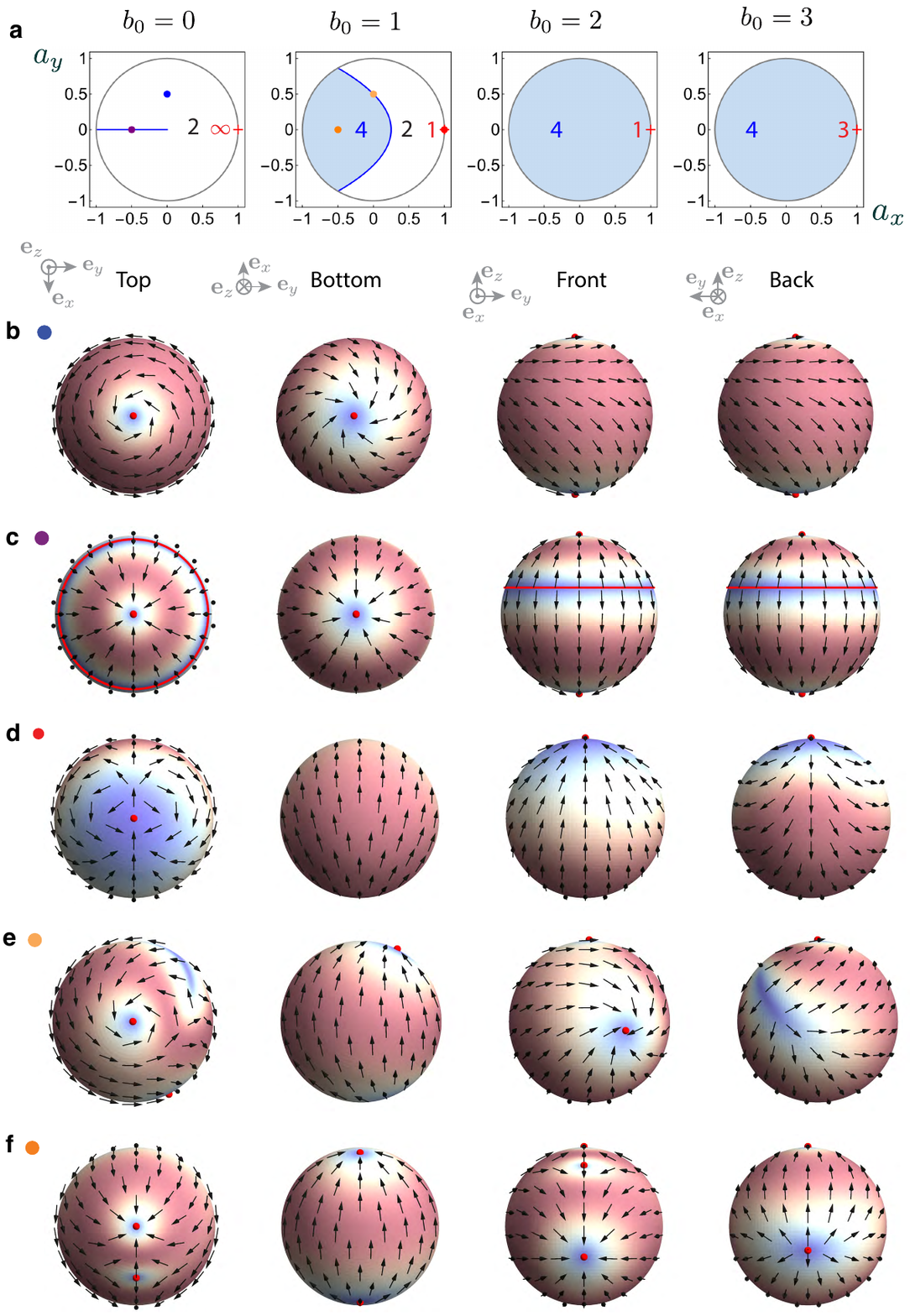}
\caption{\label{fig_3} Surface defects of the sphere tangent projection of polar fields described by affine M\"obius 
transformation with real constant coefficients. {\bf a}. Number of surface topological defects as a function of 
the parameters $a_0 \leq 1$, $\phi_0$, $b_0$. For $b_0=0$, the blue line indicates a subset of defects with an additional domain wall. {\bf b}-{\bf f}. Examples of projected tangential fields on the surface of the 
sphere (parameters corresponding to colored dots indicated in a). Color code indicates the norm of the tangential field, 
which vanishes at surface topological defects indicated by red dots. Red lines indicate domain walls. 
{\bf b}. Two antipodal spiral defects for $a_0=1/2$, $\phi_0=\pi/2$, $b_0=0$. {\bf c}. Two antipodal aster 
defects and a circumferential line where the norm of the tangent part vanishes, for $a_0=1/2$, $\phi_0=\pi$, $b_0=0$.
{\bf d}.
A $+2$ defect is located at the north pole for $a_0=1$, $\phi_0=0$, $b_0=1$. {\bf e}. Two non-antipodal spiral defects for 
$a_0=1/2$, $\phi_0=\pi/2$, $b_0=1$. The field cancels at a third point with no charge. {\bf f}. Four defects are present for $a_0=1/2$, $\phi_0=\pi$, $b_0=1$.}
\end{figure}

Projecting the vector field $\mathbf{p}$ on the surface of the sphere generally results in the formation of surface 
defects carrying a tangential topological charge (Fig. \ref{fig_3}), with the exception of the radial hedgehog for which the tangent polar field vanishes 
(Appendix \ref{app:Moebius_surface_defects}). The total topological charge of such surface defects on the sphere must 
be equal to $+2$ by the Poincar\'e-Hopf theorem \cite{lubensky1992orientational, kleman2006topological}. One such defect is located at the north pole and has in general a charge +1, as a result of 
our choice of the subset of M\"obius transformations in Eq. \ref{eq:Moebius_subset}. For axisymmetric defects with 
$b_0=0$, there is a second surface defect of charge $+1$ at the south pole (Fig. \ref{fig_3}a-c). For $\phi_0=\pi$, a polarity-reversing domain wall further appears along a circle of latitude (Fig. \ref{fig_3}c). The situation 
changes for $b_0\neq 0$. For $a=1$,  $0<b_0\leq2$, a single surface defect with charge $+2$ forms at the 
north pole (Fig. \ref{fig_3}a,d). For $a=1$ and $b_0>2$, 
there are three defects (Fig. \ref{fig_3}a). For $a \neq 1$, $2a_0(1+\cos\phi_0)\geq b_0^2$, there are two defects; not necessarily opposite to 
each other (Fig. \ref{fig_3}a,e). For $a\neq 1$, $2a_0(1+\cos\phi_0)<b_0^2$, there are $4$ separate surface 
defects (three $+1$ defects, one $-1$ defect) on the surface (Fig. \ref{fig_3}f).

\section{Anisotropy of the elastic constants}

We now discuss the defect selection due to small differences between the elastic constants $K_1$, $K_2$, $K_3$ and $K_{24}$ (Appendix \ref{subs:app:Frank_free_energy}). Introducing $\delta K_2=K_2-K_1$, $\delta K_3=K_3-K_1$ and $\delta K_{24}=K_{24}-K_1$, the free energy Eq. \ref{eq:free_energy} can be rewritten as:
\begin{align}
\label{free_energy_constant_differences}
F=\int dV \left[\frac{K_1}{2} (\partial_{\alpha} p_{\beta})^2+\frac{\delta K_2}{2} T^2 + \frac{\delta K_{3}}{2} |\mathbf{B}|^2-\frac{\delta K_{24}}{2}S_s\right]~,
\end{align}
with $T=\mathbf{p}\cdot 
(\boldsymbol{\nabla}\times \mathbf{p})$, $\mathbf{B}=\mathbf{p}\times (\boldsymbol{\nabla}\times \mathbf{p})$, $S_s=(\partial_{\alpha}p_{\alpha})^2-(\partial_{\alpha} p_{\beta}) (\partial_{\beta} p_{\alpha})$. At lowest order in a perturbation in $\delta K_2 /K_1$, $\delta K_3/K_1 $  or $\delta K_{24}/K_1$, the polarity field minimizing the free-energy $\mathbf{p}$ is still described by the M\"obius transformation, Eq. \ref{eq:Moebius}, but all defects do not have the same free energy. A selection of the most stable defect structure can be performed by choosing the parameters $a$, $b_0$ that minimize the free energy of Eq. \ref{free_energy_constant_differences}. 

For simplicity we consider separately the perturbations in $\delta K_2$, $\delta K_3$ and $\delta K_{24}$ (Fig. \ref{fig_defect_expulsion}b). Overall, if considered independently, we find numerically that anisotropic elastic constants always favor defects with $b_0=0$; minima at $b_0=0$ can then be found analytically (Appendix \ref{subs:app:Frank_free_energy}). For $\delta K_2>0$, which further penalizes twist, the family of fountain defects with $a_y=b_0=0$ and arbitrary $a_x$ (Fig. \ref{fig_defects_categories}d) and the two hedgehogs minimize the energy. For $\delta K_2<0$, which favors twist, defects with $a_x=b_0=0$ and arbitrary $a_y$ minimize the energy (polar, chiral, axisymmetric defects, Fig. \ref{fig_defects_categories}e, and two swirling defects, one obtained by rotation from the other one; Fig. \ref{fig_defects_categories}c). 

For $\delta K_3>0$, which further penalizes bend, the radial hedgehog is the only remaining global minimum; while for $\delta K_3<0$ two mirror-symmetric swirling defects (one obtained by rotation of the other one) with $a_0=1$, $b_0=0$, and $\phi_0=\pm \arccos(-1/4)$ minimize the energy (Fig. \ref{fig_defects_categories}c). 

$\delta K_{24}>0$ and $\delta K_{24}<0$ leave respectively the radial and hyperbolic hedgehog as the only minima.

\section{Active defect dynamics}

We now discuss the dynamics of polar defects of charge $+1$ or $-1$ within an active incompressible one component
polar fluid at low 
Reynolds number. As a result of anisotropic active stresses, a flow field $\mathbf{v}$ emerges, which in turn results 
in rotation of the polarity field $\mathbf{p}$. We show that at low activity, this results in an effective dynamics of the parameters $a$ and $b_0$ of the affine M\"obius transformation.

\subsection{Active flow in the small activity limit}

We consider that the active polar fluid is subjected to the stress tensor \cite{kruse2005generic}:
\begin{align}
\label{eq:stress_constitutive_equation}
\sigma_{\alpha\beta}=2\eta v_{\alpha\beta} - P \delta_{\alpha\beta} + \zeta q_{\alpha\beta}~,
\end{align}
where $v_{\alpha\beta}=(\partial_\alpha v_{\beta} + \partial_{\beta} v_{\alpha})/2$ is the symmetric strain rate tensor, $\zeta$ the magnitude of the active stress and  
$q_{\alpha\beta}=p_{\alpha}p_{\beta}-1/3\delta_{\alpha\beta}$ the nematic orientational tensor. The pressure $P$ enforces 
incompressibility of the flow, so that $\boldsymbol{\nabla}\cdot\mathbf{v}=0$.

As a result of the force balance equation within the fluid, $\partial_{\alpha}\sigma_{\alpha\beta}=0$, the flow equation 
reads:
\begin{align}
\label{eq:force_balance_equation}
\eta \Delta \mathbf{v} - \boldsymbol{\nabla} P +\zeta \mathbf{f}^a=0~,
\end{align}
with $f^a_{\alpha}=\partial_{\beta}q_{\alpha\beta}$ the normalized active force density.

\begin{figure*}
\includegraphics[width=1.5\columnwidth]{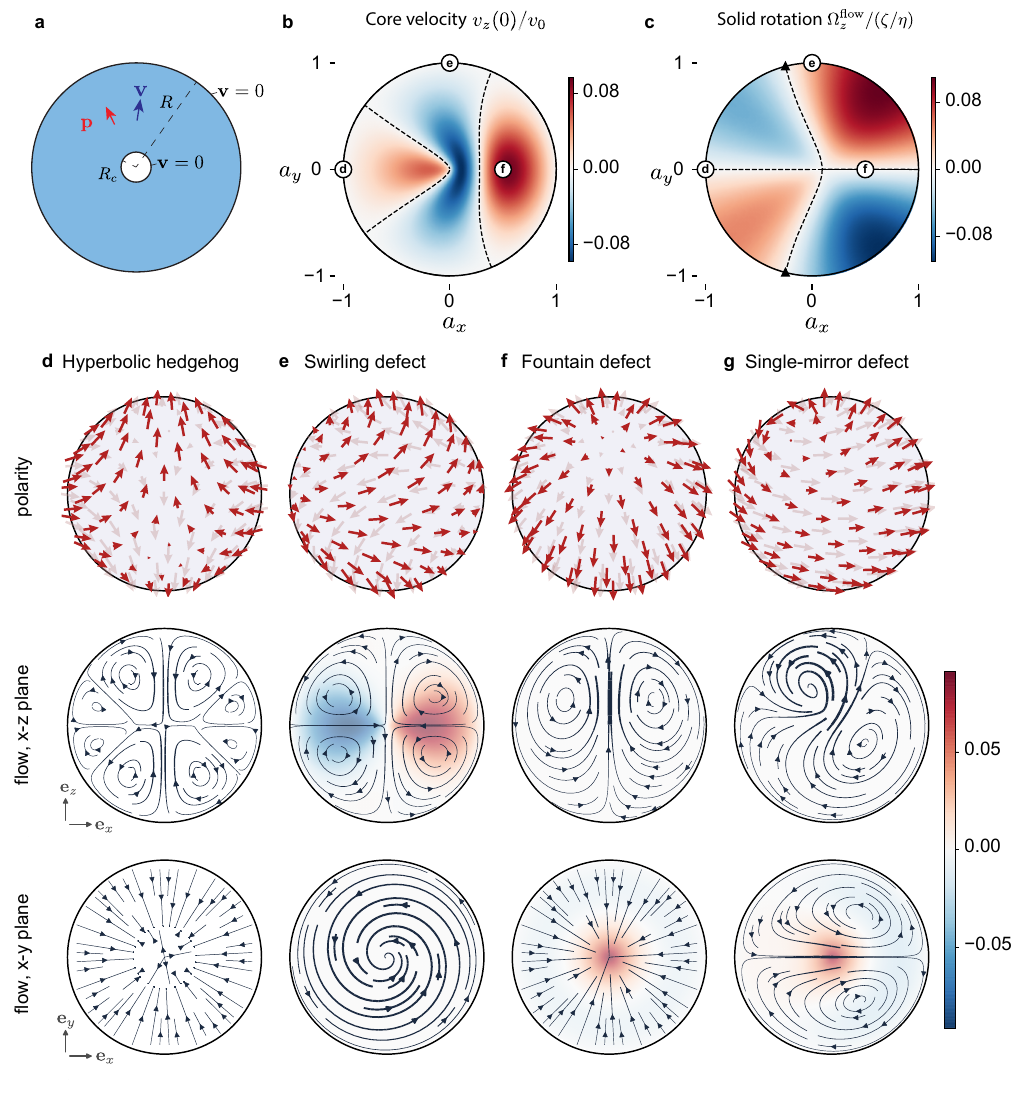}
\caption{\label{fig_flow} Flow field induced by anisotropic active stresses around topological defects. {\bf a}. Boundary conditions are chosen with vanishing velocity at an outer sphere ($r=R$) and an inner sphere $r=R_c$, taking the limit $R_c\rightarrow 0$. {\bf b}. Velocity at the core $v_z(0)$ as a function of $a$, for $b_0=0$. {\bf c}. Effective solid rotation angular velocity as a function of $a$, for $b_0=0$. {\bf d-g} Examples of polarity field (top), streamlines of the projected vector field in the $(x,z)$ and $(x,y)$ planes, for topological defects with different symmetries. Color code indicates transverse velocity, normalized to $v_0=\zeta R/\eta$. The thickness of streamlines indicates speed magnitude. d: $a=-1$, $b_0=0$. e: $a=i$, $b_0=0$. f: $a=1/2$, $b_0=0$. g: $a=1/2$, $b_0=1$. }
\end{figure*}

In appendix \ref{appendix:active_flow}, we explicitly solve Eq. \ref{eq:force_balance_equation} using an expansion in (complex) vectorial spherical harmonics. 
We calculate the flow for a defect contained within a spherical domain of radius $R$ denoted $\mathcal{V}$, with vanishing velocity at the outer boundary of the sphere (Fig. \ref{fig_flow}a). We also impose vanishing velocity on an inner sphere of radius $R_c$ and then take the limit $R_c\rightarrow 0$. We give in Fig. \ref{fig_flow}d-g a few examples of flow patterns for various values of $a$ and $b_0$. The flow fields must respect the original symmetries of the polarity field (Fig. \ref{fig_defects_categories}, \ref{fig_flow}). Because of its radial symmetry and flow incompressibility, the radial hedgehog does not elicit any active flow. In the case of the hyperbolic hedgehog $(a_0=1, \phi_0=\pi, b_0=0)$, a flow emerges, forming four loops of vortices (Fig. \ref{fig_flow}d). 

The velocity $\mathbf{v}(0)$ at the core of the  defect is obtained by first calculating the flow at a given value of  $R_c$ and then taking the limit $R_c \rightarrow 0$. Taking the limit in this order can generate a discontinuity at the origin with a non vanishing velocity $\mathbf{v}(0)$. In appendix \ref{appendix:subsec:flow_vanishing_velocity}, we find the following velocity at the core of the defects:
\begin{align}
\label{eq:velocity_origin}
\mathbf{v}(0)=&\frac{3\zeta R}{32 \pi \eta}\int_{\mathcal{S}} d\Omega  p_r (4p_r \mathbf{e}_r-\mathbf{p})~.
\end{align}
In contrast to the average polarity defined in Eq. \ref{eq:net_polarity}, $\mathbf{v}(0)$ is an effective net polarity vector characterising the defect structure, which depends quadratically on $\mathbf{p}$ and is unchanged under the transformation $\mathbf{p} \leftrightarrow - \mathbf{p}$. Although the flow has a non zero-velocity at the core, we consider here a situation where the defect core is pinned and is not advected by the flow.

We then define the angular velocity $\boldsymbol{\Omega}^{\rm flow}$ as $I_{\alpha\beta} \Omega_{\beta}^{\rm flow}=L_{\alpha}$, with $I_{\alpha\beta}=\int_{\mathcal{V}} dV[|\mathbf{X}|^2 \delta_{\alpha\beta}- X_{\alpha} X_{\beta}]$ and $\mathbf{L}$  the tensor of inertia and angular momentum of the flow, at unit mass density. We obtain:
\begin{align}
\boldsymbol{\Omega}^{\rm flow}=&\frac{3 \zeta }{40 \pi\eta}\int_{\mathcal{S}} d\Omega  p_r \mathbf{e}_r\times\mathbf{p}~,
\end{align}
with $\mathcal{S}$ the unit sphere, and $d\Omega = \sin\theta d\theta d\phi$.

We plot the magnitude of the core velocity and flow effective solid rotation in Fig. \ref{fig_flow}b,c for $b_0=0$, where the defect pattern is axisymmetric and both $\mathbf{v}(0)$ and $\boldsymbol{\Omega}^{\rm flow}$ align with the $\mathbf{e}_z$ axis. By symmetry, swirling defects have no core-velocity but generically an effective solid rotation (Figs. \ref{fig_flow}b,c, e) while fountain defects do not rotate but generally have a non-zero core velocity (Figs. \ref{fig_flow}b,c,f). Both the solid rotation angular velocity and the core velocity do not vanish in general outside of these two categories (Fig. \ref{fig_flow}b, c, g).

\subsection{Dynamics of defects in the small activity limit}
We now consider the hydrodynamic equation for polarity dynamics \cite{kruse2005generic}:
\begin{align}
\label{Dynamic_equation_polarity}
D_t p_{\alpha} = \frac{1}{\gamma} h_{\alpha} + \nu v_{\alpha\beta}  p_{\beta} +\lambda p_{\alpha}~,
\end{align}
where $D_t p_{\alpha}=\partial_t p_{\alpha} + v_{\gamma} \partial_{\gamma}  p_{\alpha} +\omega_{\alpha\beta} p_{\beta}$ 
denotes the corotational derivative with $\omega_{\alpha\beta}=(\partial_\alpha v_\beta - \partial_\beta 
v_\alpha)/2$ the antisymmetric part of the velocity gradient, $h_{\alpha}=-\delta F/\delta p_{\alpha}$ is the molecular 
field with $F$ given by Eq. \ref{eq:free_energy}, $\gamma$ is the rotational viscosity, and $\nu$ is a 
flow-alignment coupling parameter. The Lagrange multiplier $\lambda$ enforces the  modulus of the polarity 
$\vert\mathbf{p}\vert=1$. We consider the evolution of the polarity field within the spherical domain $\mathcal{V}$, with free boundary conditions, $\partial_r \mathbf{p}|_{r=R}=0$.

The relaxation time of the polarity dynamics towards equilibrium, 
in the absence of activity is of order 
$\gamma R^2/K$.
 In the following we consider the case where this time is small compared to the active flow time scale 
$\eta/|\zeta|$, i.e. that $\gamma R^2|\zeta|/(\eta K)\ll 1$.  This corresponds to considering only small  defects with a size $R\ll \ell_a$, where  
$\ell_a=\sqrt{(K \eta)/(|\zeta| \gamma)}$ is the active length.
In that limit, the polarity field around the defect 
remains constrained on the space of passive equilibrium solutions determined by M\"obius transformations (Eq. 
\ref{eq:Moebius}), and active flows drive a dynamics in the space  ($a_0$, $\phi_0$, $b_0$) that 
indexes the polarity fields of defects of charge $1$. In this space, the molecular field $\mathbf{h}$ vanishes.

Once Eq. \ref{eq:force_balance_equation} is solved for the velocity field
 within a spherical domain of radius $R$, 
in the limit of small activity 
$\gamma \zeta R^2/(\eta K)\ll 1$, 
the dynamics of the polarity field can be projected onto the space of polarity 
fields minimizing the energy $F$ (Appendix \ref{appendix:proj_polarity_eq}). Denoting by roman indices $m,n...$ the parameters $a_0$, $\phi_0$, $\Re(b)$, $\Im(b)$,  $\Re(c)$ and $\Im(c)$, we find that the equation of evolution for these parameters reads (Appendix \ref{appendix:proj_polarity_eq}):
\begin{align}
\label{eq:projected_dynamics}
 g_{mn}\frac{d n}{dt} = &\int_{\mathcal{V}} dV (\partial_{m} p_{\alpha})(-v_{\gamma} \partial_{\gamma} p_{\alpha} - \omega_{\alpha\beta} p_{\beta} + \nu v_{\alpha\beta} p_{\beta})~,\nonumber\\
g_{mn}=&\int_{\mathcal{V}} dV  (\partial_{m} p_{\alpha})(\partial_{n} p_{\alpha})~,
\end{align}
where the integrals are calculated over the spherical domain $\mathcal{V}$ of radius $R$. Here $g_{mn}$ is a metric tensor in the space of M\"obius transformations parameters.

The dynamics in the space $a_0$, $\phi_0$, $b_0=\Re(b)$ is found from the dynamics of $a$, $b$, $c$, by projecting on the subspace of affine M\"obius transformations with real constant coefficient (Appendix \ref{appendix:projection_affine}). Denoting $D_t a$, $D_t b_0$ corotational derivatives which iterate the dynamics of $a$, $b_0$ by employing solid rotations to stay in the subspace $a$, $b_0$, we find that they can be written:
\begin{align}
\label{dynamic_equation_a}
D_t a=&\frac{da}{dt}   -\frac{b_0(1+a)}{1-a} \frac{d c}{dt} ~,\\
\label{dynamic_equation_b0}
D_t  b_0=&\Re\left[\frac{d b}{dt}-\frac{b_0^2}{1-a}\frac{dc}{dt}-\frac{1-a}{1-\bar{a}}\overline{\frac{d c}{dt}} \right]~,
\end{align}
where $da/dt$, $db/dt$, $dc/dt$ are obtained from Eq. \ref{eq:projected_dynamics} at given values of $a$, $b_0$. The corotational dynamics {is singular} for $a=1$, but we treat here this case as a limit case.

\subsection{Defect contained within a sphere: defect selection induced by active flow}

We now discuss the dynamics in the space $0< a_0\leq 1$, $\phi_0$, $b_0\geq 0$ obtained by the flow defined by Eqs. \ref{dynamic_equation_a}-\ref{dynamic_equation_b0}. 
We note that because of the mirror reflection connecting defects with $\phi_0\leftrightarrow -\phi_0$ (Appendix \ref{app:mirror_symmetry_relation}), it is sufficient to study only the  dynamics within the restricted space $0\leq\phi_0\leq \pi$. In the limit of low activity that we consider, if we normalize time by $\eta/|\zeta|$ and space by the system size $R$, only two control parameters remain: the sign of $\zeta$, with $\zeta>0$ ($<0$) corresponding to the contractile (extensile) case, and the flow-coupling parameter $\nu$.

For a radial hedgehog $(a_0=1, \phi_0=0, b_0=0)$ the flow vanishes identically due to the radial symmetry, and the radial hedgehog is always a fixed point of the dynamics. A linear stability analysis in the space $(a,b_0)$ around $a=1$, $b_0=0$ shows that the radial hedgehog is stable for $\zeta>0$, $\nu>1$ (contractile case) or for $\zeta<0$, $\nu<-1$ (extensile case) (Appendix \ref{appendix:hedgehog_stability}). 

The hyperbolic hedgehog is also a fixed point of the dynamics, for symmetry reasons. Indeed, in the hyperbolic hedgehog configuration, the polarity field is axisymmetric and is entirely contained within each $\mathbf{e}_r, \mathbf{e}_{\theta}$ slice, with no component along $\mathbf{e}_{\phi}$. It  has a mirror symmetry with respect to the $(x,y)$ plane and the velocity field satisfies the same symmetries. Away from the hyperbolic hedgehog, moving along the $a_0$ or $b_0$ axis breaks the mirror symmetry with respect to the $(x,y)$ plane; rotation of angle $\phi_0$ induces a $\phi$ component of the polarity field; and a transformation with $b_0\neq 0$ additionally breaks axisymmetry. Since the flow field does not break any of these symmetries, the hyperbolic hedgehog is a fixed point. Its stability can be determined analytically: in the extensile case $\zeta<0$, the hyperbolic hedgehog is always unstable, while in the contractile case $\zeta>0$ it is stable for (Appendix \ref{app:hyperbolic_hedgehog_stability}):
\begin{align}
\frac{3520209}{3071543}\simeq 1.15<\nu<\frac{365981}{77225}\simeq 4.74~.
\end{align}

The circle $a_0=1$, $b_0=0$ is invariant under the dynamics also for symmetry reasons: these defects are axisymmetric, they have an inversion center and are invariant by a mirror symmetry with respect to the equatorial plane $z=0$ (Appendix \ref{app:inversion_symmetry}-\ref{app:improper_rotations}). Axisymmetry is broken in the direction $b_0\neq0$ and the inversion center is lost for $a_0<1$ or $b_0\neq 0$. In addition to the radial and hyperbolic hedgehogs ($\phi_0=0$ or $\phi_0=\pi$), the possible angles $\phi_0$ corresponding to fixed points on the circle are determined by the equation (Appendix \ref{app:fixed_point_circle}):
\begin{align}
1432264 \nu  \cos 3 \phi_0+6 (50421+176063 \nu ) \cos 2 \phi_0 \nonumber\\
+1311 (2401+1257 \nu) \cos \phi_0+ 1051638+365306 \nu=0~,
\end{align}
and come in pairs $\phi_0\leftrightarrow -\phi_0$, here each defect can be obtained by a rotation of the other one.

\begin{figure}
\includegraphics[width=1.0\columnwidth]{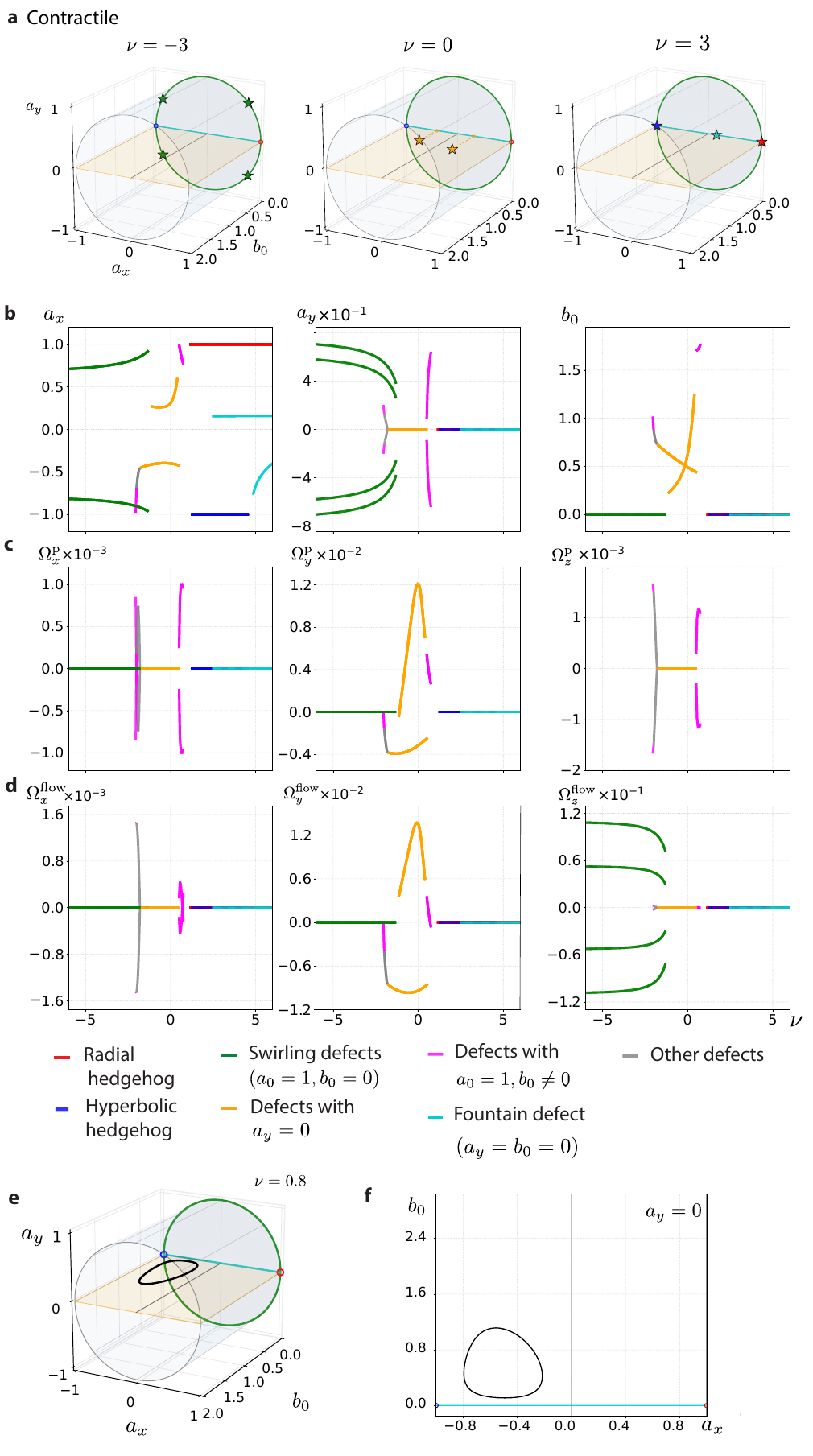}
\caption{\label{fig_fixed_points} Selected fixed points in the contractile case, $\zeta>0$. {\bf a}. Positions of identified fixed points (stars) in the $a_x$, $a_y$, $b_0$ space, with values of $\nu$ as indicated. {\bf b}. Coordinates $a_x$, $a_y$, $b_0$ of numerically identified fixed points as a function of $\nu$. Fixed points are identified with a resolution $\Delta \nu=0.05$. {\bf c} Components of the defect structure angular velocity vector $\boldsymbol{\Omega}^p$ for each fixed point. Rotating defect configurations appear for intermediate values of $\nu$. {\bf d} Effective solid angular velocity $\boldsymbol{\Omega}^{\rm flow}$ associated to the steady-state flow. {\bf e, f}. Limit cycle (black loop) in the space $a_x$, $a_y$, $b_0$ (e) and in the space $a_x$, $b_0$ ($a_y=0$) (f) for $\nu=0.8$ and in the contractile case, $\zeta>0$.}
\end{figure}

\begin{figure}
\includegraphics[width=1.0\columnwidth]{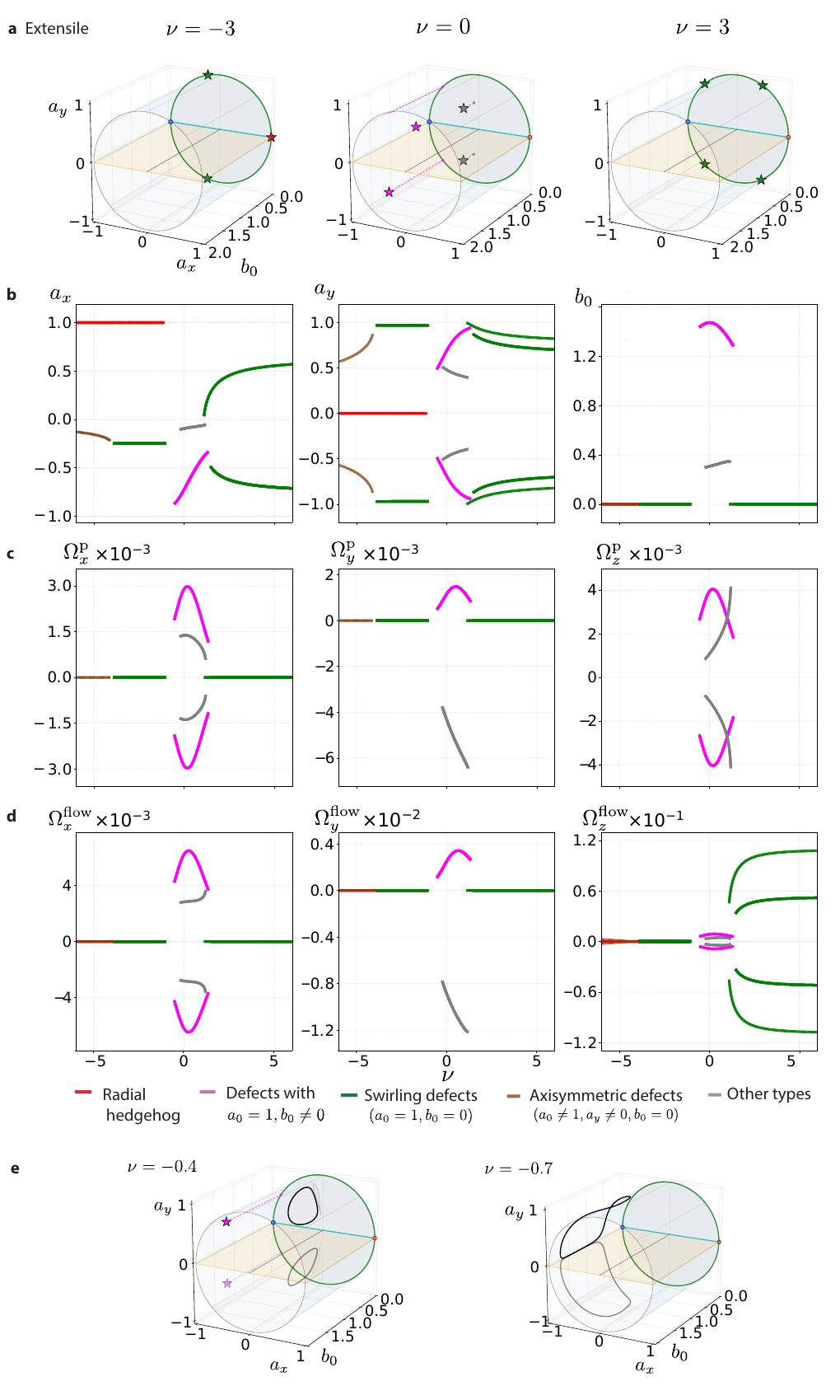}
\caption{\label{fig_fixed_points_extensile} Selected fixed points and limit cycles by active flows in the extensile case, $\zeta< 0$. {\bf a-d} As in Fig. \ref{fig_fixed_points}, for $\zeta<0$. {\bf e}. Limit cycle (black loops) and fixed points (stars) for two values of $\nu$.}
\end{figure}

In order to further identify stable fixed points, we rely on a numerical search performed both  in the contractile ($\zeta>0$) and extensile ($\zeta<0$) cases. We numerically iterate the dynamics of $a$ and $b_0$, calculating the flow with a vectorial spherical harmonics expansion with degree $\ell$ up to $\ell_{\rm max}=50$. We investigate the convergence of the dynamics towards fixed points, for various initial conditions. We typically find coexistence of several fixed points at a given value of $\nu$. The stable fixed points are identified as described in Appendix \ref{app:Numerical_search} and they are plotted in Fig. \ref{fig_fixed_points}-\ref{fig_fixed_points_extensile} as a function of $\nu$. Rotating defect structures are identified by calculating the defect structure angular velocity vector $\boldsymbol{\Omega}^{\rm p}$ (Appendix \ref{appendix:projection_affine}). We also defined an effective solid rotation angular velocity of the flow $\boldsymbol{\Omega}^{\rm flow}$, which shows broadly similar trends to the defect structure angular velocity $\boldsymbol{\Omega}^{\rm p}$, but is not equal to it (Figs. \ref{fig_fixed_points},\ref{fig_fixed_points_extensile}).
We note however that the structure angular velocity $\boldsymbol{\Omega}^{\rm p}$ is uniquely defined, while the effective angular velocity $\boldsymbol{\Omega}^{\rm flow}$ involves an arbitrary choice of the averaging of the flow.
Because of numerical limitations, regions with strongly localized variation in the field (such as happening for $a_0\rightarrow 0$) are not included in the analysis.

In the contractile case, swirling defects ($a_0=1$, $b_0=0$) are the only identified stable configurations for sufficiently negative values of $\nu$ (Fig. \ref{fig_fixed_points}a,b). Consistent with their symmetry, these defects do not show a rotating structure, $\boldsymbol{\Omega}^{\rm p}=0$ (Fig. \ref{fig_fixed_points}c; $\Omega_z^{\rm p}$ is not defined in that case due to invariance of the pattern around the $z$ axis), but they generate a flow with an effective solid angular velocity around their symmetry axis (Fig. \ref{fig_fixed_points}d
). For large positive values of $\nu$, the hyperbolic and radial and then only the radial hedgehog are identified stable defects; they are also not rotating and they do not generate an effective solid rotation (Fig. \ref{fig_fixed_points}c,d). At large enough values of $\nu$ two other non-rotating ``fountain" defects are possible stable solutions (Fig. \ref{fig_fixed_points}). In a range of values of $\nu$ around $\nu=0$, two stable fixed points emerge at $b_0 \neq 0$ on the plane $a_y=0$; these defects are rotating (non zero $\boldsymbol{\Omega}^{\rm p}$). 
They belong to the $C_s$ symmetry group and they have a mirror symmetry with respect to the plane ($\mathbf{e}_x$, $\mathbf{e}_z$) (Appendix \ref{app:mirror_symmetry_relation}, \ref{app:improper_rotations}).
Consistent with this symmetry, the angular velocity vectors describing the defect structure rotation $\boldsymbol{\Omega}^{\rm p}$ and the solid rotation part of the flow $\boldsymbol{\Omega}^{\rm flow}$ are along $\mathbf{e}_y$; i.e. around the vector normal to their plane of symmetry (Fig. \ref{fig_fixed_points}c,d).
For small but positive $\nu$, a second pair of fixed points in the same symmetry group $C_s$ but with $|a|=1$ also emerges, those are rotating defects. We note that for an interval of values of $\nu$ below $\nu=1$, no stable fixed point is identified (Fig. \ref{fig_fixed_points}b). In a narrow range of negative $\nu$, two additional solutions (one with $C_s$ symmetry and one without symmetry) also appear (Fig. \ref{fig_fixed_points}b). We could also identify a limit cycle in the plane $a_y=0$ for values of $\nu$ around $0.8$ (Fig. \ref{fig_fixed_points}e,f).

We note that trajectories in the $a, b$ space may in some cases converge towards the line $a_0=0$ or in the direction $b_0\rightarrow \infty$; such dynamics is not reported here as numerics become imprecise  in the limit $a_0/(1+b_0^2)\ll 1$ (Appendix \ref{sec:C3}): the field varies strongly near the $\mathbf{e}_z$ axis, which requires large values of $\ell_{\rm max}$ for the dynamics to be captured numerically.

In the extensile case, the radial hedgehog is a stable structure for large negative values of $\nu$, together with a pair of chiral axisymmetric defects exhibiting flow rotation around $\mathbf{e}_z$ (Fig. \ref{fig_fixed_points_extensile}a-b).
As $\nu$ is increased but still negative, a pair of non-rotating swirling defects with opposite values of $\phi_0$ emerges (Fig. \ref{fig_fixed_points_extensile}a-c).
At large positive values of $\nu$, two pairs of non-rotating swirling defects are the only identified structures; these defects have a non-zero effective solid angular velocity $\Omega_z^{\rm flow}$ similar to the large negative $\nu$ limit of the contractile case (Fig. \ref{fig_fixed_points_extensile}a-d). At intermediate values of $\nu$ around $\nu=0$, rotating defect configurations with $b_0\neq 0$ appear; one pair has no specific symmetry; while another pair satisfies $|a|=1$ and has $C_s$ symmetry with a mirror plane of symmetry. These defects in general have a rotating structure and a rotating flow (Fig. \ref{fig_fixed_points_extensile}c-d). We could also identify two limit cycles for negative values of $\nu$; one of them lies on the surface $a_0=1$ (Fig. \ref{fig_fixed_points_extensile}e).

\section{Conclusion}

Here we have shown that three-dimensional polar point defects with topological charge $+1$, minimizing distortion in the one-constant approximation, have a structure which can be described up to solid rotations by three texture parameters $a_x$, $a_y$, $b_0$. This is in contrast with the corresponding situation in two dimensions, where point defects are indexed by a single variable, continuously varying between aster, spiral and vortex configurations \cite{kruse2004asters, degennes1993physics}. In three dimensions, the high degree of degeneracy of the elastic energy leads to diverse structures with various degrees of broken symmetries, including defect structures with a global symmetry of a polar vector, a pseudovector, or an overall nematic structure in the case of the hyperbolic hedgehog (Fig. \ref{fig_defects_categories}). Our analysis carries over to polar defects with charge $-1$, which are obtained by a simple flip $\mathbf{p} \rightarrow -\mathbf{p}$; since we considered active flows driven by nematic active stress (Eq. \ref{eq:stress_constitutive_equation}), these defects have the same active flow and selection of fixed points as $+1$ defects.

We have shown that introducing anisotropy in the elastic constants and active flow driven by contractile or extensile stress leads to selection in the defect configuration. Taken separately, anisotropy in the elastic constants always favor axisymmetric defects ($b_0=0$). In the low activity limit, active flow favors a small subset of fixed points in the $a$, $b_0$ space, whose position depends on the flow-coupling parameter $\nu$. For intermediate values of $\nu$, rotating defects appear with a constant angular velocity of the defect structure. Defect selection induced by anisotropic Frank constants or active flow can further protect the defect against an expulsion route where the field distortion concentrates around a line (Fig. \ref{fig_defect_expulsion}a).

Except for stationary swirling defects ($a_0=1$, $b_0=0$) which can be identified analytically, we found all the other fixed points and limit cycles numerically. We cannot exclude that additional stable structures could be found with higher numerical precision.

We considered here the case where a defect center is immobilized at the origin and results for active flows are obtained by computing the flow field with no-slip boundary condition at the inner sphere. Releasing these constraints, we expect that defects with a non-zero velocity at the origin $\mathbf{v}(0)$ (Eq. \ref{eq:velocity_origin}, excluding the case of swirling defects $b_0=0$, $a_0=1$) would in general exhibit a self-propelled motion that we did not consider here. For an unpinned defect in a finite passive system with fixed boundary conditions for the polarity field, in the one-constant approximation, only the swirling defects ($a_0=1$, $b_0=0$) which also have vanishing net polarity $\mathbf{P}$ would indeed stay centered \cite{brezis1986harmonic}. In addition, modifying the boundary condition for the flow on the external boundary (here taken to no-slip boundary condition) would likely modify the defect selection.

The mathematical structure of passive three dimensional defects described by M\"obius transformations has similarities with two-dimensional skyrmions, topological solitons of a unit polar field defined on a planar spatial domain \cite{belavin1975metastable, woo1977pseudoparticle, piette1995dynamics} whose topology is realized physically as magnetic skyrmions in condensed matter systems \cite{nagaosa2013topological}. Therefore, we expect that a similar approach can be used to investigate the active dynamics of baby skyrmions on an infinite flat surface or on the surface of a sphere. 

\begin{acknowledgments}
G.S. thanks K. Kruse for initial discussions on three-dimensional defects and K. Andreadis for discussions.
LLM tools (various versions of Claude, Gemini, ChatGPT) were used to help with code generation, language editing and some of the mathematical derivations; notably the ``route for defect expulsion" part.
\end{acknowledgments}

\appendix

\section{Stereographic projections in real and polarity space}
\label{app:stereographic_projections}
The stereographic projections map a point in real space $\mathbf{X}$ with cartesian coordinates $(u_x, u_y, u_z)$ and spherical coordinates $(r,\theta,\phi)$ to $(r,z)$ with the complex $z$ defined by:
\begin{align}
\label{eq:z_definition}
z
=&\frac{u_x+i u_y}{r-u_z}
=\cot \frac{\theta}{2} e^{i\phi},
\end{align}
and a point on the unit sphere in polarity space labeled by spherical coordinates $(\alpha,\psi)$ to a complex 
\begin{align}
\label{eq:zP_definition}
z_P=
\cot\frac{\alpha}{2} e^{i\psi}~.
\end{align}
$z_P$ and $z$ belong to the extended complex plane $\mathbb{C}_{\infty}$. 

Conversely, given coordinates $z,r$ and $z_P$, the real and polarity vectors $\mathbf{X}$ and $\mathbf{p}$ are given by:
\begin{align}
\mathbf{X}=&\frac{r}{1+|z|^2}\left(\begin{array}{c}z+\bar{z} \\ -i(z-\bar{z})  \\ |z|^2-1 \end{array}\right)~,\label{eq:X_function_z}\\
\mathbf{p}=&\frac{1}{1+|z_P|^2}\left(\begin{array}{c}z_P+\bar{z}_P \\ -i(z_P-\bar{z}_P)  \\ |z_P|^2-1 \end{array}\right)~.\label{eq:p_function_of_zp}
\end{align}

We now give useful relations associated to the introduction of $z$, $z_P$.
The distance between two unit polarity vectors $\mathbf{p}_1$, $\mathbf{p}_2$ with associated stereographic projections $z_P^1$, $z_P^2$ is
\begin{align}
\label{eq:p_distance}
|\mathbf{p}_1-\mathbf{p}_2|^2= \frac{4|z_P^1-z_P^2|^2}{(1+|z_P^1|^2)(1+|z_P^2|^2)}~,
\end{align}
which follows from Eq. \ref{eq:p_function_of_zp}.

The complex vectors $\partial_{z_P} \mathbf{p}$ and $\partial_{\bar{z}_P} \mathbf{p}$ are given by, using  Eq. \ref{eq:p_function_of_zp}:
\begin{align}
\label{eq:dzPp}
\partial_{z_P} \mathbf{p}=\frac{1}{(1+|z_P|^2)^2}\left(\begin{array}{c}1-\bar{z}_P^2 \\ -i(1+\bar{z}_P^2)  \\ 2 \bar{z}_P \end{array}\right)~,
\end{align}
and $\partial_{\bar{z}_P} \mathbf{p}=\overline{\partial_{z_P} \mathbf{p}}$.
These vectors satisfy the identities
\begin{align}
(\partial_{z_P} \mathbf{p} )\cdot\mathbf{p}=&0 ~,\label{eq:dzpp_cdot_p}\\
(\partial_{z_P} \mathbf{p} )\times\mathbf{p}=&i \partial_{z_P} \mathbf{p}~,\label{eq:identity_dzpp_cross_p}\\
(\partial_{z_P} \mathbf{p} )\cdot(\partial_{z_P} \mathbf{p} )=&0~,\label{eq:identity_dzpp_cdot_dzpp}\\\
(\partial_{z_P} \mathbf{p} )\cdot(\partial_{\bar{z}_P} \mathbf{p} )=&\frac{2}{(1+|z_P|^2)^2}~\label{eq:dzpp_cdot_dzbpp},\\
(\partial_{z_P} \mathbf{p} )\times(\partial_{\bar{z}_P} \mathbf{p} )=&-\frac{2i}{(1+|z_P|^2)^2} \mathbf{p}~\label{eq:dzpp_times_dzbpp},
\end{align}
and identities obtained by taking the conjugate values of these relations.

Denoting by $\mu$ the cartesian coordinates in real space, $\mathbf{e}_\mu$ the cartesian basis, and $\boldsymbol{\nabla}=\mathbf{e}_\mu  \partial_\mu$ the gradient operator, one also finds using $\boldsymbol{\nabla} r=\mathbf{e}_r=\mathbf{X}/r$, and Eq. \ref{eq:z_definition}, \ref{eq:X_function_z} :
\begin{align}
\boldsymbol{\nabla} r=&\frac{1}{1+|z|^2}\left(\begin{array}{c}z+\bar{z} \\ -i(z-\bar{z})  \\ |z|^2-1 \end{array}\right)~,\label{eq:nablar}\\
\boldsymbol{\nabla} z=&\frac{1}{2r}\left(\begin{array}{c}1-z^2 \\i(1+z^2) \\2z\end{array}\right)~,\label{eq:nablaz}
\end{align}
and $\boldsymbol{\nabla} \bar{z}=\overline{\boldsymbol{\nabla} z}$. These vectors satisfy:
\begin{align}
\label{eq:dotproductdrdz}
\boldsymbol{\nabla} r\cdot \boldsymbol{\nabla} z=\boldsymbol{\nabla} r\cdot \boldsymbol{\nabla} \bar{z}= \boldsymbol{\nabla} z\cdot \boldsymbol{\nabla} z=0~,\\
\label{eq:dotproductdzdbz}
\boldsymbol{\nabla} r\cdot \boldsymbol{\nabla} r=1, \boldsymbol{\nabla} z\cdot \boldsymbol{\nabla} \bar{z}=\frac{(1+|z|^2)^2}{2r^2}~.
\end{align}

The volume element in real space $dV=r^2 dr d\Omega$, where $d\Omega=\sin\theta d\theta d\phi$ is the infinitesimal solid angle, can be rewritten:
\begin{align}
dV=r^2 dr |\partial_{\rho_x} \mathbf{e}_r \times \partial_{\rho_y} \mathbf{e}_r| d\rho_x d\rho_y ~,
\end{align}
where $\rho_x$, $\rho_y$ are reals defined by $z=\rho_x +i \rho_y$.
Introducing the Wirtinger derivatives $\partial_z$ and $\partial_{\bar{z}}$, one has $\partial_{\rho_x}=\partial_z+\partial_{\bar{z}}$ and $\partial_{\rho_y}=i(\partial_z-\partial_{\bar{z}})$. 
Similar to Eqs. \ref{eq:dzpp_cdot_p}-\ref{eq:dzpp_cdot_dzbpp}, the vector $\mathbf{e}_r$ satisfies:
\begin{align}
\label{eq:dz er}
\partial_{z} \mathbf{e}_r=\frac{1}{(1+|z|^2)^2}\left(\begin{array}{c}1-\bar{z}^2 \\ -i(1+\bar{z}^2)  \\ 2 \bar{z} \end{array}\right)~,
\end{align}
and
\begin{align}
(\partial_{z} \mathbf{e}_r )\cdot\mathbf{e}_r =&0 ~,\\
(\partial_{z} \mathbf{e}_r  )\times\mathbf{e}_r=&i \partial_{z} \mathbf{e}_r ~,\label{eq:identity_dzp_cross_p}\\
(\partial_{z} \mathbf{e}_r  )\cdot(\partial_{z} \mathbf{e}_r )=&0~,\\
(\partial_{z}\mathbf{e}_r )\cdot(\partial_{\bar{z}} \mathbf{e}_r )=&\frac{2}{(1+|z|^2)^2}~,\\
(\partial_{z} \mathbf{e}_r )\times(\partial_{\bar{z}} \mathbf{e}_r )=&-\frac{2i}{(1+|z|^2)^2} \mathbf{e}_r
\end{align}
and therefore, since $\partial_{\rho_x} \mathbf{e}_r \times \partial_{\rho_y} \mathbf{e}_r=-2i \partial_{z} \mathbf{e}_r \times \partial_{\bar{z}} \mathbf{e}_r$, one obtains:
\begin{align}
\label{eq:area_element}
dV=\frac{4r^2}{(1+|z|^2)^2} dr dS~,
\end{align}
with $dS=d\rho_x d\rho_y$.

\section{Free energy of distortion under stereographic projection}

\subsection{One-constant approximation}
\label{free_energy_stereographic_projection_one_constant_approximation}
The free energy of distortion (Eq. \ref{eq:free_energy}) of a ball of radius $R$ of a polar field reads, in the one constant approximation:
\begin{align}
F=\int dV\left[\frac{K}{2}  (\partial_{\alpha} p_{\beta})(\partial_{\alpha} p_{\beta})\right].
\end{align}
Using that $(\partial_{\alpha} p_{\beta})(\partial_{\alpha} p_{\beta})$=$(\partial_\alpha \mathbf{p})\cdot (\partial_\alpha \mathbf{p})$ and that
\begin{align}
\label{eq:dmup_decomposition}
\partial_{\alpha} \mathbf{p}=(\partial_\alpha z_P) \partial_{z_P} \mathbf{p} +(\partial_\alpha \bar{z}_P )\partial_{\bar{z}_P} \mathbf{p} ~,
\end{align}
one finds using Eqs. \ref{eq:identity_dzpp_cdot_dzpp}-\ref{eq:dzpp_cdot_dzbpp}:
\begin{align}
(\partial_\alpha \mathbf{p})\cdot (\partial_\alpha \mathbf{p})=\frac{4(\boldsymbol{\nabla} z_P) \cdot (\boldsymbol{\nabla} \bar{z}_P )}{(1+|z_P|^2)^2}~.
\end{align}
We then use that $z_P$ is a function of $r,z, \bar{z}$ to write
\begin{align}
\label{eq:decomposition_dz_P}
\boldsymbol{\nabla}   z_P =( \partial_r z_P) \boldsymbol{\nabla} r + ( \partial_z z_P) \boldsymbol{\nabla}  z + ( \partial_{\bar{z}} z_P) \boldsymbol{\nabla} \bar{z}~,
\end{align}
and we finally obtain using Eqs. \ref{eq:nablar}-\ref{eq:nablaz}, Eqs. \ref{eq:dotproductdrdz}-\ref{eq:dotproductdzdbz}, the expression for the volume element Eq. \ref{eq:area_element}, and the identity $\overline{\partial_z f}= \partial_{\bar{z}} \bar{f}$ for a complex function $f$:
\begin{align}
F=&4 K \int_0^R dr \int_{\mathbb{C}_{\infty}} dS \frac{1}{(1+|z_P|^2)^2}\left[\frac{2 r^2}{(1+|z|^2)^2} |\partial_r z_P|^2\right.\nonumber\\
&\left.+|\partial_z z_P |^2+ |\partial_{\bar{z} }z_P|^2\right]~,
\end{align}
which we report in Eq. \ref{eq:F_complex}. This expression for the case where $z_P$ does not depend on $r$ was given in Ref. \cite{doring1968point} in the study of Bloch points in micromagnetism.

The charge $q$ of the defect, measured on a sphere of radius $r$ surrounding the center of the defect, is defined by the integral on the sphere, Eq. \ref{eq:charge_definition}. A change of coordinates from $\theta, \phi$ to $\rho_x, \rho_y$ gives:
\begin{align}
q=-\frac{1}{4\pi}\int_{\mathbb{C}_{\infty}} dS \mathbf{p}\cdot[\partial_{\rho_x} \mathbf{p} \times \partial_{\rho_y} \mathbf{p}]~.
    \end{align}
    
Using Eq. \ref{eq:dzpp_times_dzbpp}, one then finds:
\begin{align}
\label{eq:charge_appendix}
q=&\frac{1}{\pi} \int_{\mathbb{C}_{\infty}} dS  \frac{|\partial_z z_P|^2 - | \partial_{\bar{z}} z_P|^2}{(1+|z_P|^2)^2}\nonumber\\
=&\frac{1}{\pi} \int_{\mathcal{S}_p}  d{\rm Re}(z_P) d{\rm Im}(z_P) \frac{1}{(1+|z_P|^2)^2}~,
\end{align} 
where a change of variable has been performed from $z$ to $z_P$, and the second integral is performed on the space $\mathcal{S}_p$ mapped by $z_P$.
In a region $R_c<r<R$ free of defect, the charge is conserved, because it takes integer values and  the field, and therefore the charge, are continuous.
The free energy can then be rewritten:
\begin{align}
\label{eq:F_rewritten}
F=&4K \pi q(R-R_c) \nonumber\\
&+ 4 K \int_{R_c}^{R} dr \int_{\mathbb{C}_{\infty}} dS \frac{1}{(1+|z_P|^2)^2}\left[\frac{2 r^2}{(1+|z|^2)^2} |\partial_r z_P|^2\right.\nonumber\\
&\left.\hspace{5cm}+2  |\partial_{\bar{z} }z_P|^2\right]~.
\end{align}
where we introduce an inner sphere of radius $R_c$ and then take the limit $R_c\rightarrow 0$, in order to pin the defect at the origin.
For a fixed, positive value of the charge $q$, the free energy is minimized by $\partial_r z_P=\partial_{\bar{z}} z_P=0$. Therefore $z_P$ does not depend on $r$ and is a holomorphic function of $z$.

Holomorphic functions that map the extended complex plane $\mathbb{C}_{\infty}$ on itself are rational functions, i.e. ratios of two polynomials $P$ and $Q$ of respective degrees $n_p$ and $n_q$ and not sharing a common root: $z_P=P(z)/Q(z)$ \cite{manton2004topological}. The values of $z$ that map to $z_P$ are then obtained by solving the polynomial equation
\begin{align}
\label{eq:polynomial_z_P}
P(z) - z_P Q(z)=0~.
\end{align}
There are in general $N_p=\max(n_p,n_q)$ roots to Eq. \ref{eq:polynomial_z_P}, except for the special cases (i) $n_p<n_q$, $z_P= 0$ and (ii) $N_p=n_p=n_q$, $a_p-z_P a_q= 0$, where $a_p$ and $a_q$ are the leading coefficients of $P$ and $Q$. In case (i), there are $n_p$ roots to Eq. \ref{eq:polynomial_z_P}, to which the solution  $z\rightarrow \infty$ of $z_P=P(z)/Q(z)$ with multiplicity $n_q-n_p$ can be added. In case (ii), there are $N_p-k$ roots of Eq. \ref{eq:polynomial_z_P}, to which the solution  $z\rightarrow \infty$ of $z_P=P(z)/Q(z)$ with multiplicity $k$ can be added. 
$\mathcal{S}_p$ is therefore  $\mathbb{C}_{\infty}$ mapped $N_p$ times. The charge is then
\begin{align}
q=2N_p  \int_0^{\infty} dP \frac{P}{(1+P^2)^2}=N_p~.
\end{align}
For $N_p=1$, $z_P(z)$ is a M\"obius transformation:
\begin{align}
z_P=\frac{az+b}{cz+d}~,
\end{align}
with $ad-bc\neq 0$.

\subsection{Relaxing the one-constant approximation}
\label{subs:app:Frank_free_energy}
\subsubsection{Elastic Frank free energy}
We start from the elastic Frank free energy in Eq. \ref{eq:free_energy}, which we rewrite here as:
\begin{align}
F=&\int dV\left[\frac{1}{2} K_1 S^2+ \frac{1}{2} K_2 T^2+ \frac{1}{2} K_3  |\mathbf{B}|^2 -\frac{1}{2} K_{24} S_s\right]\\
S=&\partial_{\alpha} p_{\alpha}\label{eq:def_S}\\
T=&\mathbf{p}\cdot (\boldsymbol{\nabla}\times \mathbf{p})\label{eq:def_T}\\
\mathbf{B}=&\mathbf{p}\times (\boldsymbol{\nabla}\times \mathbf{p})\label{eq:def_B}\\
S_s=&(\partial_{\alpha} p_{\alpha})^2-(\partial_{\alpha} p_{\beta}) (\partial_{\beta} p_{\alpha})
\end{align}
where $S$, $T$, $\mathbf{B}$, correspond to splay, twist, bend; and $-K_{24} S_s/2$ is the saddle-splay energy density. 
We then rewrite the free energy:
\begin{align}
\label{eq:free_energy_deviation_constant}
F=\int dV \left[\frac{K_1}{2} (\partial_{\alpha} p_{\beta})^2+\frac{\delta K_2}{2} T^2 + \frac{\delta K_{3}}{2} |\mathbf{B}|^2-\frac{\delta K_{24}}{2}S_s\right]
\end{align}
where we have introduced $\delta K_2=K_2-K_1$, $\delta K_3=K_3-K_1$, and $\delta K_{24}=K_{24}-K_1$. With these definitions, the one-constant approximation is recovered for $\delta K_2=\delta K_3=\delta K_{24}=0$. To arrive at this result, we have used the identity:
\begin{align}
S^2+T^2+|\mathbf{B}|^2-S_s=& (\partial_{\alpha} p_{\beta})^2~.
\end{align}
It is convenient to rewrite Eq. \ref{eq:free_energy_deviation_constant} in the form:
\begin{align}
\label{eq:free_energy_deviation_constant_rewritten}
F=&\int dV \left[\frac{K_1+\delta K_{24}}{2} (\partial_{\alpha} p_{\beta})^2+\frac{\delta K_2-\delta K_{24}}{2} T^2\right. \nonumber\\
&\left.+ \frac{\delta K_{3}-\delta K_{24}}{2} |\mathbf{B}|^2-\frac{\delta K_{24}}{2}S^2\right]~.
\end{align}

\subsubsection{Frank free energy following stereographic projection}

Since the term in $(\partial_{\alpha} p_{\beta})^2$ in Eq. \ref{eq:free_energy_deviation_constant_rewritten} was evaluated in terms of the function $z_P(r,z,\bar{z})$ in the previous section, we now evaluate the terms in $T^2$, $|\mathbf{B}|^2$, $S^2$.
We find starting from Eqs. \ref{eq:def_S}-\ref{eq:def_B}:
\begin{align}
S-iT =& \mathbf{e}_\alpha \cdot( \partial_\alpha \mathbf{p} - i (\partial_\alpha\mathbf{p})\times \mathbf{p})~,\nonumber\\
\mathbf{B}=&- p_{\alpha} \partial_{\alpha} \mathbf{p}~.
\end{align}
Then using Eq. \ref{eq:dmup_decomposition}
and the identity \ref{eq:identity_dzpp_cross_p}, one finds:
\begin{align}
S-iT=&2 (\boldsymbol{\nabla} z_P) \cdot (\partial_{z_P}\mathbf{p})~,\\
\mathbf{B}=&-2 \Re[(\mathbf{p}\cdot \boldsymbol{\nabla} z_P) (\partial_{z_P} \mathbf{p} )]~.
\end{align}
We then use Eq. \ref{eq:decomposition_dz_P}, the evaluation of $ \boldsymbol{\nabla} r $, $\boldsymbol{\nabla}  z $, and $ \boldsymbol{\nabla} \bar{z}$ from Eqs.  \ref{eq:nablar}-\ref{eq:nablaz}, and the expressions for $\mathbf{p}$ and $\partial_{z_P}\mathbf{p}$ \ref{eq:p_function_of_zp}-\ref{eq:dzPp}, to finally obtain:
\begin{align}
S-i T=&\frac{2( \partial_z z_P)(1+z \bar{z}_P)^2}{r(1+|z_P|^2)^2}-\frac{2( \partial_{\bar{z}} z_P)(\bar{z}-\bar{z}_P)^2}{r(1+|z_P|^2)^2}\nonumber\\
&+\frac{4 (\partial_r z_P)(\bar{z}-\bar{z}_P)(1+z\bar{z}_P)}{(1+|z|^2)(1+|z_P|^2)^2}\label{eq:app_SiT}~,\\
\mathbf{B}
=&-2 \Re[\Lambda  (\partial_{z_P} \mathbf{p} )]~,\\
\Lambda=&(\partial_r z_P) \left(1-\frac{2 | z-z_P| ^2}{\left(1+|z|^2\right) \left(1+|z_P|^2\right)}\right)\nonumber\\
&+(\partial_z z_P) \frac{(z_P-z) \left(z \bar{z}_P+1\right)}{r(1+|z_P|^2)}\nonumber\\
&+(\partial_{\bar{z}} z_P)  \frac{(\bar{z}_P-\bar{z}) \left(\bar{z} z_P+1\right)}{r(1+|z_P|^2)}~,\\
|B|^2
=&\frac{4 |\Lambda|^2}{(1+|z_P|^2)^2 }~,\label{eq:app_B2}
\end{align}
which together with Eq. \ref{eq:area_element}, can be used to evaluate Eq. \ref{eq:free_energy_deviation_constant_rewritten} in terms of the function $z_P(r,z,\bar{z})$.

\subsubsection{Frank free energy for M\"obius transformations}

We now evaluate the free energy, in the case of M\"obius transformation for which $\partial_r z_P=\partial_{\bar{z}}z_P=0$, for a sphere of radius $R$. In that case the free energy takes the form
\begin{align}
F=&\int_0^R dr \int_{\mathbb{C}_{\infty}} dS \bigg[\frac{4 (K_1+\delta K_{24})|\partial_z z_P|^2}{(1+|z_P|^2)^2}\nonumber\\
&+8(\delta K_2-\delta K_{24}) \frac{(\Im(( \partial_z z_P)(1+z \bar{z}_P)^2))^2}{ (1+|z|^2)^2(1+|z_P|^2)^4  }\nonumber\\
&+ 8(\delta K_{3}-\delta K_{24}) \frac{ |(\partial_z z_P) (z_P-z) \left(z \bar{z}_P+1\right)|^2 }{(1+|z|^2)^2 (1+|z_P|^2)^4}\nonumber\\
& -8\delta K_{24} \frac{( \Re(( \partial_z z_P)(1+z \bar{z}_P)^2))^2}{(1+|z|^2)^2(1+|z_P|^2)^4} \bigg]~.
\end{align}

\begin{figure}
\includegraphics[width=1.0\columnwidth]{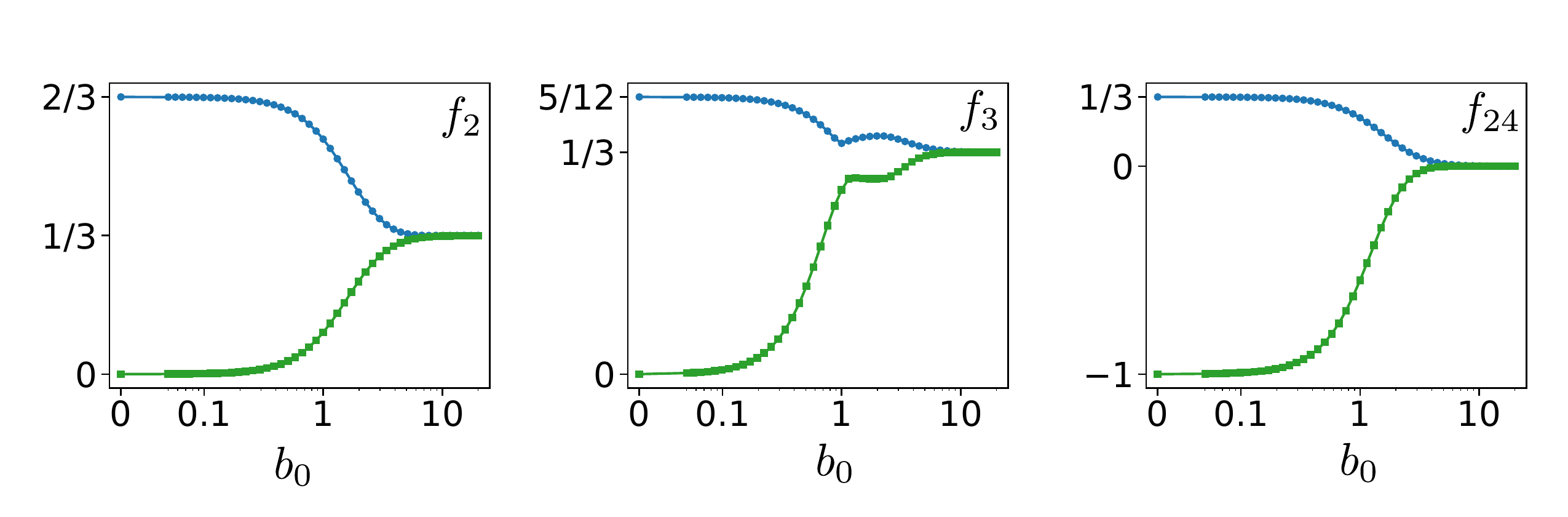}
\caption{\label{fig_max_b0} Numerically calculated minima (green) and maxima (blue) of the functions $f_2$, $f_3$, $f_{24}$ over $a$ at fixed $b_0$, as a function of $b_0$. }
\end{figure}

One then obtains for the case of an affine M\"obius transformation $z_P=az+b_0$ with real $b_0$:

\begin{widetext}
\begin{align}
\label{eq:expression_f_affine_Moebius}
F =& 4 \pi R K_1 + 8 R \delta K_2  \int_{\mathbb{C}_{\infty}} dS \frac{\big(\Im[a(1+\bar{a}|z|^2+b_0 z)^2]\big)^2}{(1+|z|^2)^2(1+|a z +b_0|^2)^4} 
+ 8 R \delta K_3  \int_{\mathbb{C}_{\infty}} dS \frac{|a|^2|(a-1)z+b_0|^2 |1+\bar{a} |z|^2 +b_0 z|^2}{(1+|z|^2)^2(1+|a z +b_0|^2)^4} \nonumber\\
&+4R\delta K_{24}  \int_{\mathbb{C}_{\infty}} dS \frac{|a|^2\left[(1+|z|^2)(1+|a z+b_0|^2)-2|1+ \bar{a} |z|^2 + b_0 z|^2\right]}{(1+|z|^2)(1+|a z + b_0|^2)^3}~.
\end{align}
\end{widetext}
which can be rewritten
\begin{align}
F=&4 \pi R [K_1 +\delta K_2  f_2(a,b_0)
+ \delta K_3
f_3(a,b_0) \nonumber\\
&+ \delta K_{24} f_{24}(a,b_0)]~,
\end{align}
where the functions $f_2$, $f_3$, $f_{24}$ are defined by the integrals in Eq. \ref{eq:expression_f_affine_Moebius}. $f_2$ and $f_3$ are positive functions.
Using the inequality $|1+z\bar{z}_P|^2\leq (1+|z|^2)(1+|z_P|^2)$ and the expression for the charge \ref{eq:charge_appendix}, one can also verify that $f_{24}\geq -1$. 
Numerically plotting the functions $f_2$, $f_3$, $f_{24}$ shows that their minima and maxima are all located at $b_0=0$ (Fig. \ref{fig_max_b0}).
The functions $f_2$, $f_3$, $f_{24}$ can then be evaluated analytically for $b_0=0$. 

One finds $f_2|_{b_0=0}=\frac{2 \sin ^2\phi_0}{3}$, and $f_3|_{b_0=0}$, $f_{24}|_{b_0=0}$ are lengthy functions of their arguments $a_0$, $\phi_0$.
$f_2|_{b_0=0}$ is minimized and vanishes for $\phi_0=0$ or $\pi$ (a global minimum), and takes its maximal value $2/3$ for $\phi_0=\pi/2$ or $\phi_0=3\pi/2$. 
$f_3|_{b_0=0}$ is minimized and vanishes for $a_0=1$, $\phi_0=0$ (radial hedgehog, a global minimum), and takes its maximum value $5/12$ for $a_0=1$, $\phi_0=\arccos(-1/4)$ and $\phi_0=-\arccos(-1/4)$. 
$f_{24}|_{b_0=0}$ has a maximum $1/3$ at $a_0=1$, $\phi_0=\pi$ and a (global) minimum $-1$ at $a_0=1$, $\phi_0=0$. 

\section{Polarity field described by M\"obius transformations}

\subsection{General M\"obius transformations}
\label{sec_appendix:General_moebius_transformations}
Here we discuss the M\"obius transformation $\mathcal{M}$:
\begin{align}
\label{eq:app_Moebius}
z_P=\frac{az+b}{cz+d},~ ad-bc\neq 0
\end{align}
Since the redefinition $a\rightarrow \alpha a$, $b\rightarrow \alpha b$, $c\rightarrow \alpha c$, $d\rightarrow \alpha d$ with any  complex number $\alpha$ leaves the transformation invariant, one can take $\alpha=1/\sqrt{ad-bc}$ and impose $ad-bc=1$. M\"obius transformations can be mapped onto the set of $2\times2$ complex matrices \cite{needham1997visual}:
\begin{align}
\label{eq_Moebius_set_matrices}
\left\{ \Xi \left(\begin{array}{cc}a & b\\c & d\end{array}\right) \right\}, \Xi \in \mathbb{C}^{\times} ~,
\end{align}
with $ad-bc=1$, such that $\pm \left(\begin{array}{cc}a & b\\c & d\end{array}\right)$ are two representatives of the set with determinant $1$. Compositions of M\"obius transformations correspond to products of their associated matrices.

A M\"obius transformation $\mathcal{M}$ can be mapped to a polarity field $\mathbf{p}(\mathbf{X};a,b,c,d)$ with angles $\alpha(\theta,\phi)$, $\psi(\theta, \phi)$ (Eq. \ref{eq:def_angles_p}) by solving the equation that follows from Eqs. \ref{eq:app_Moebius} and \ref{eq:z_definition}-\ref{eq:zP_definition}:
\begin{align}
\label{eq:app_general_solution}
\cot \frac{\alpha}{2} e^{i\psi}=\frac{a \cot\frac{\theta}{2} e^{i\phi}+b}{c \cot\frac{\theta}{2} e^{i\phi}+d}~.
\end{align}
\subsection{Mapping by rotations to affine transformations with real constant coefficient}
\label{subsec:mapping_by_rotations}
\subsubsection{Rotations of M\"obius transformations}
Rotations of  the sphere $\mathcal{S}\rightarrow \mathcal{S}'=\mathcal{R}[\mathcal{S}]$ correspond to transformations $z\rightarrow z'=\mathcal{R}[z]$, where $z$, $z'$ are the stereographic projections of the coordinates on the spheres $\mathcal{S}$, $\mathcal{S}'$. The rotation $\mathcal{R}$ has an associated matrix $R$ which is itself a M\"obius transformation:
\begin{align}
\label{eq:rotation_matrix}
\pm \left(\begin{array}{cc}
\alpha & \beta \\
-\bar{\beta} & \bar{\alpha}\end{array}\right), |\alpha|^2+|\beta|^2=1
\end{align}
where $\alpha$ and $\beta$ are two complex numbers. This matrix is part of the group $\rm{SU}(2)$, and is indexed by 3 real degrees of freedom. These 3 degrees of freedom can be mapped to 3 angles characterizing an arbitrary rotation of space.  The rotation of angle $\Omega$ around the axis $\mathbf{n}$ with $|\mathbf{n}|=1$ takes the form:
\begin{align}
\alpha = \cos \frac{\Omega}{2}+i n_z \sin \frac{\Omega}{2}~,\nonumber \\
\beta= (i n_x - n_y)\sin\frac{\Omega}{2} ~.\label{eq:C5}
\end{align} 

How are solid rotations of the polar fields mapped on M\"obius transformations? We consider a polar field described by the M\"obius transformation $z_P(z)$. Following the rotation $\mathcal{R}$, $z_P$ is transformed to $z'_P=\mathcal{R}[z_P]$ and  $z$ to $z'=\mathcal{R}[z]$. As a result, the function $z_P'(z')$ is given by:
\begin{align}
\label{eq:app_effect_of_rotations}
z'_P=\mathcal{R}[z_P]=\mathcal{R}\left[\frac{ a z+b}{c z+d}\right] = \mathcal{R}\left[\frac{a \mathcal{R}^{-1}[z'] +b}{c \mathcal{R}^{-1}[z']+d}\right] ~.
\end{align}
Using the mapping to matrices (Eq. \ref{eq_Moebius_set_matrices}) and rules of compositions of M\"obius transformations, this corresponds to:
\begin{align}
\label{eq:rotation_product_matrix}
\left(\begin{array}{cc}a' & b' \\
c' & d'\end{array}\right)
=\Xi \left(\begin{array}{cc}
\alpha & \beta \\
-\bar{\beta} & \bar{\alpha}\end{array}\right)
\cdot
\left(\begin{array}{cc}a & b \\
c & d\end{array}\right)
\cdot 
\left(\begin{array}{cc}
\bar{\alpha} & -\beta \\
\bar{\beta} & \alpha\end{array}\right)~,
\end{align}
with $\Xi \in \mathbb{C}^{\times}$ an arbitrary non-zero complex number. This gives explicitly:
\begin{align}
\label{eq:Moebius_rotation}
\frac{1}{\Xi} a'=&a |\alpha|^2 + b \alpha\bar{\beta}+ c \bar{\alpha} \beta +d |\beta|^2\nonumber \\
\frac{1}{\Xi} b'=&-\alpha\beta a + \alpha^2 b - \beta^2 c + d \alpha\beta\nonumber\\
\frac{1}{\Xi}c'=&-a \bar{\alpha}\bar{\beta}- b \bar{\beta}^2+ c \bar{\alpha}^2 +d \bar{\alpha}\bar{\beta}\nonumber\\
\frac{1}{\Xi} d'=&|\beta|^2 a - \alpha\bar{\beta} b-  \bar{\alpha} \beta c + d |\alpha|^2~.
\end{align}

\subsubsection{Rotations of general M\"obius transformations to affine M\"obius transformations with real constant coefficient}
\label{subsubsec:appendix_rotation_Moebius_to_affine}
For an arbitrary M\"obius transformation $\mathcal{M}$: $z_P=(az +b)/(c z +d)$, we ask if it is possible to find a rotation $\mathcal{R}$ resulting in an affine M\"obius transformation with real constant coefficient $\tilde{\mathcal{M}}$: $z_P=a'z+b'$, such that:
\begin{align}
\label{eq:Moebius_decomposition}
\mathcal{M}=\mathcal{R}[\tilde{\mathcal{M}}]~.
\end{align}

To a transformation $\mathcal{M}$ is associated an infinite set of $2\times 2$ matrices (Eq. \ref{eq_Moebius_set_matrices}). Here we assume that $d\neq 0$ and choose the matrix among that set such that $d=1$:
 \begin{align}
\mathcal{M}:&  \left(\begin{array}{cc}a & b\\c & 1\end{array}\right)~.
\end{align}
The case $d=0$ can be treated by continuous extension.
Up to a transformation $\tilde{\mathcal{M}}$ we associate the matrix:
\begin{align}
\tilde{\mathcal{M}}:&  \left(\begin{array}{cc}a' & b_0\\0 & 1\end{array}\right), a'\neq 0, b_0 \in \mathbb{R} ~.
\end{align}
With these choices, eq. \ref{eq:Moebius_decomposition} is equivalent to the decomposition:
\begin{align}
 \left(\begin{array}{cc}a & b\\c & 1\end{array}\right)  = \Xi R \cdot \left(\begin{array}{cc}a' & b_0\\0 & 1\end{array}\right) \cdot R^{-1}
\\
 \left(\begin{array}{cc}a' & b_0\\0 & 1\end{array}\right)  =\frac{1}{\Xi}R^{-1} \cdot  \left(\begin{array}{cc}a & b\\c & 1\end{array}\right) \cdot R\label{eq:decomposition_intermediate_2}
\end{align}
where $R$ is the rotation matrix associated to $\mathcal{R}$, and $\Xi$ is a scaling complex factor which ensures that the constraint $d=1$ is satisfied. The question is then to verify that for any $a$, $b$, $c$ a rotation matrix $R$ and values of $a'$, $b_0$ satisfy Eq. \ref{eq:decomposition_intermediate_2}.

Eq. \ref{eq:decomposition_intermediate_2} is equivalent to Eq. \ref{eq:rotation_product_matrix} with $R^{-1}=\left(\begin{array}{cc}
\alpha & \beta \\
-\bar{\beta} & \bar{\alpha}\end{array}\right)$, $\Xi=|\beta|^2 a - \alpha\bar{\beta} b-  \bar{\alpha} \beta c + |\alpha|^2$ and
\begin{align}
-a \bar{\alpha}\bar{\beta}- b \bar{\beta}^2+ c \bar{\alpha}^2 + \bar{\alpha}\bar{\beta}=0\label{eq:condition_alpha_beta_cprime}~,\\
\Im \left(\frac{-\alpha\beta a + \alpha^2 b - \beta^2 c +  \alpha\beta}{|\beta|^2 a - \alpha\bar{\beta} b-  \bar{\alpha} \beta c +  |\alpha|^2}\right)=0~.\label{eq:condition_alpha_beta_im}
\end{align}
Eqs. \ref{eq:condition_alpha_beta_cprime} and \ref{eq:condition_alpha_beta_im} form 3 real equations, for 3 unknown real coefficients required to specify $\alpha$ and $\beta$ with the condition $|\alpha|^2+|\beta|^2=1$. This counting argument suggests that a solution can be found. 

Indeed,
for $b\neq0$, one has $\alpha\neq 0$; introducing $z_0=\beta/\alpha$, one finds from Eq. \ref{eq:condition_alpha_beta_cprime}:
\begin{align}
- \bar{b} z_0^2+(1-\bar{a}) z_0 +\bar{c}=0
\end{align}
which admits one or two solutions for $z_0$. The condition $|\alpha|^2+|\beta|^2=1$ results in $|\alpha|^2=1/(1+|z_0|^2)$. Denoting $z_1=(1-a) z_0 + b -c z_0^2$ and $z_2=a |z_0|^2-b \bar{z_0}- c z_0 + 1$, Eq. \ref{eq:condition_alpha_beta_im} becomes $\Im(\alpha^2 z_1/(|\alpha|^2z_2))=0$ which is automatically verified if $z_1=0$ and fixes the phase of $\alpha$ if $z_1\neq 0$.

For $b=0$, a solution to Eqs. \ref{eq:condition_alpha_beta_cprime}-\ref{eq:condition_alpha_beta_im} is provided by $\alpha=0$, $|\beta|^2=1$ and the condition $\Im(-\beta^2 c/a)=0$ fixes the phase of $\beta$.

We therefore conclude that under solid rotations, defects characterized by general M\"obius transformations can be transformed into defects characterized by the subset of affine M\"obius transformations with real constant coefficient, Eq. \ref{eq:Moebius_subset}.
\subsubsection{Unique representatives of equivalence classes}
\label{app:subsubsec:unique_representative}
In the following, we say that two M\"obius transformations are in the same equivalence class, if they are related by a solid rotation, in the sense of Eq. \ref{eq:app_effect_of_rotations}. Here we ask which additional constraints on $a$, $b_0$ ensure that an affine M\"obius transformation $z_P=az+b_0$ with real $b_0$ is a unique representative of its equivalence class. Two defects described by the affine M\"obius transformations $z_P=a'z + b_0'$ and $z_P=a z +b_0$ with $b_0, b_0' \in \mathbb{R}$ and $a, a' \in \mathbb{C}^{\times}$ are in the same equivalence class if there are two complex numbers $\alpha, \beta \in \mathbb{C}$, $\alpha\bar{\alpha}+\beta\bar{\beta}=1$, and a non-zero complex $\Xi \in \mathbb{C}^{\times}$, such that, following Eq. \ref{eq:rotation_product_matrix}:
\begin{align}
\left(\begin{array}{cc}a' & b_0' \\
0& 1\end{array}\right)
=&\Xi \left(\begin{array}{cc}
\alpha & \beta \\
-\bar{\beta} & \bar{\alpha}\end{array}\right)
\cdot
\left(\begin{array}{cc}a & b_0 \\
0 & 1\end{array}\right)
\cdot 
\left(\begin{array}{cc}
\bar{\alpha} & -\beta \\
\bar{\beta} & \alpha\end{array}\right)~,
\end{align}
giving the set of equations:
\begin{align}
\frac{1}{\Xi}=&|\beta|^2 a -\alpha\bar{\beta} b_0 + |\alpha|^2~,\nonumber\\
\frac{ a'}{\Xi}=&a |\alpha|^2+b_0\alpha\bar{\beta}  +|\beta|^2~,\nonumber\\
\frac{ b_0'}{\Xi}= &(1-a)\alpha \beta  + \alpha^2 b_0~,\nonumber\\
0=&\bar{\beta}(b_0\bar{\beta}- (1-a)\bar{\alpha}) ~.\label{eq:solid_rotation_affine_last}
\end{align}
 One solution of Eq. \ref{eq:solid_rotation_affine_last}, $\beta=0$, leads to $|\alpha|=1$, $\Xi=1$,  $a'=a$, $b_0'= \alpha^2 b_0$. Since $b_0'$ and $b_0$ are real, this imposes $\alpha=\pm1$, corresponding to a trivial identity transformation, or $\alpha=\pm i$, corresponding to a rotation of $\pi$ around $\mathbf{e}_z$ of the polar field. In that latter case, $b_0'=-b_0$, such that this rotation corresponds to a change of sign of $b_0$, and one can impose $b_0\geq0$.
 
For $a\neq 1$, the second solution of Eq. \ref{eq:solid_rotation_affine_last} is $\beta=(1-\bar{a}) \alpha/b_0$, giving then $\Xi=1/(a|\alpha|^2(1+ |1-a|^2/b_0^2))$ and
\begin{align}
a'=\frac{1}{a}, b_0'= \frac{b_0}{a} e^{2i\phi_{\alpha}}~,
\end{align}
where $\alpha=|\alpha| e^{i\phi_{\alpha}}$ with $0\leq \phi_{\alpha}<2\pi$. Since $b_0'$ is real positive, this implies that $\phi_{\alpha}=\phi_0/2$ (or $\phi_{\alpha}=\phi_0/2+\pi$)and the rotation sends a defect $z_P=az+b_0$ to the defect $z_P=a'z+b_0'$ with:
\begin{align}
\label{eq:transformation_one_over_a}
a'=\frac{1}{a}, \quad b_0'=\frac{b_0}{|a|}~.
\end{align}
Overall, a unique representative of the equivalence class can be found by requiring, for instance, that  $b_0\geq 0$, together with $0< a_0<1$, or $a_0=1$, $0\leq \phi_0\leq \pi$.

\subsubsection{Infinitesimal rotations}
\label{appendix:infinitesimal_rot}
Here we consider an affine M\"obius transformation with real constant coefficient $\tilde{\mathcal{M}}$, $z_P=az+b_0$, that is perturbed towards a general M\"obius transformation $\mathcal{M}$:
\begin{align}
z_P'=\frac{(a+\delta a)z + b_0+\delta b}{\delta c z+1+\delta d }
\end{align}
with $\delta a$, $\delta b$, $\delta c$, $\delta d$ four infinitesimal complex numbers. We then ask about the infinitesimal solid rotation that rotates the perturbed M\"obius transformation towards an affine M\"obius transformation with real constant coefficient. This amounts to finding infinitesimal complex numbers $\delta \alpha$ with $\Re(\delta \alpha)=0$ (imposed by Eq.~\eqref{eq:C5})  , $\delta \beta$, $\delta \Xi$, $\delta a'$ and an infinitesimal real number $\delta b_0'$ such that:
\begin{align}
\left(\begin{array}{cc}a+\delta a & b_0 +\delta b \\
\delta c & 1+\delta d \end{array}\right)=
(1+\delta\Xi) \times\nonumber\\
\left(\begin{array}{cc}
1+\delta\alpha& \delta \beta\\
-\bar{\delta\beta} &1+ \bar{\delta \alpha}\end{array}\right)
\cdot\left(\begin{array}{cc}a +\delta a'& b_0 +\delta b_0' \\
0& 1\end{array}\right)
\nonumber\\
\cdot 
\left(\begin{array}{cc}
1+\overline{\delta\alpha} & -\delta\beta \\
\overline{\delta\beta} &1+\delta \alpha\end{array}\right)
\end{align}
with 
which can also be rewritten:
\begin{align}
\label{eq:infinitesimal_rotation_decomposition}
\left(\begin{array}{cc}\delta a'& \delta b_0' \\
0& 0\end{array}\right)= \left(\begin{array}{cc}\delta a & \delta b \\
\delta c & \delta d \end{array}\right)-
\left(\begin{array}{cc}
\delta\alpha& \delta \beta\\
-\bar{\delta\beta} & \bar{\delta \alpha}\end{array}\right)\cdot
\left(\begin{array}{cc}a & b_0 \\
0 & 1\end{array}\right)\nonumber\\
+
\left(\begin{array}{cc}a& b_0 \\
0 & 1 \end{array}\right)
\cdot 
\left(\begin{array}{cc}
\delta\alpha & \delta\beta \\
-\overline{\delta\beta} &\overline{\delta \alpha}\end{array}\right)
-\delta \Xi \left(\begin{array}{cc}a & b_0 \\
0& 1\end{array}\right)~.
\end{align}
Following Eq. \ref{eq:C5}, the infinitesimal rotation described by $\delta \alpha$, $\delta\beta$ corresponds to a rotation of angle $\delta \Omega$ around an axis $\mathbf{n}$ according to:
\begin{align}
\label{eq:infinitesimal_rotation_connection}
\delta \alpha=&i n_z \frac{\delta \Omega}{2},~\delta \beta=(i n_x -n_y)  \frac{\delta \Omega}{2}~.
\end{align}
For $a\neq 1$, Eq. \ref{eq:infinitesimal_rotation_decomposition} is solved by taking $\delta\beta=\bar{\delta c}/(1-\bar{a})$, $\delta \Xi=\delta d + b_0 \delta c/(1-a)$ and
\begin{align}
\delta a'=&\delta a   -\frac{b_0(1+a)}{1-a} \delta c-a \delta d~,\\
\delta b_0'=&\Re\left[ \delta b-\frac{b_0^2}{1-a}\delta c-\frac{1-a}{1-\bar{a}}\overline{\delta c} -b_0 \delta d \right]~.
\end{align}
The value of $\delta \alpha$ ensures, for $b_0\neq 0$, that the change $\delta b_0'$ is real:
\begin{align}
\delta\alpha=\frac{i}{2 b_0 } \Im\left[ \delta b-b_0 \delta d - \frac{b_0^2-1+\bar{a}}{1-a} \delta c\right]~.
\end{align}
For $b_0=0$, $a \neq 1$, $\delta\alpha$ is unspecified as the defect is axisymmetric around $\mathbf{e}_z$ and $\delta \alpha$ corresponds to an infinitesimal rotation around $\mathbf{e}_z$ (Eq. \ref{eq:infinitesimal_rotation_connection}). There is no infinitesimal rotation that can remove an imaginary perturbation in $\delta b-(1-a)\overline{\delta c}/(1-\bar{a})$. Such perturbations break the axisymmetry of $b_0=0$ (Appendix \ref{app:Axisymmetric_defects}) and do not occur in the dynamics considered here.

For $a=1$, there is no infinitesimal rotation that can remove a perturbation in $\delta c$, and $\delta \beta$ is not specified.

For $b_0=0$, $a=1$, neither $\delta \alpha$ nor $\delta \beta$ are specified as the hedgehog defect is fully isotropic; and perturbations in $\delta c$ or the imaginary part of $\delta b$ cannot be removed by an infinitesimal rotation.

\subsection{Properties of polarity fields described by affine M\"obius transformations with real constant coefficient}
\label{sec:C3}
Here we discuss the properties of the polar vector field associated to the M\"obius transformation $ z_P=a_0 e^{i\phi_0} z +b_0 $ with $b_0\geq 0$ and $0<a_0\leq 1$.

\subsubsection{Explicit expression of the polar vector field} 
Inverting the stereographic projections Eqs. \ref{eq:stereographic_proj_x}-\ref{eq:stereographic_proj_p}, the affine M\"obius transformation (Eq. \ref{eq:Moebius_subset}) corresponds to a polar field with angles $\alpha$, $\psi$ defined in Eq. \ref{eq:def_angles_p}, given by:
\begin{align}
\label{eq_alpha_psi_linear_Moebius}
\cot\frac{\alpha}{2} e^{i\psi}= a_0 \cot\frac{\theta}{2} e^{i (\phi+\phi_0)} + b_0~.
\end{align}
or, separating relations for $\alpha$ and $\psi$:
\begin{align}
\label{eq:explicit_alpha_psi}
\cot^2\frac{\alpha}{2} =&a_0^2 \cot^2\frac{\theta}{2} + b_0^2 +2a_0 b_0  \cot\left(\frac{\theta}{2}\right) \cos(\phi+\phi_0)~\nonumber\\
\tan \psi=&\frac{a_0 \sin(\phi+\phi_0) }{a_0  \cos(\phi+\phi_0)+b_0 \tan \frac{\theta}{2}}~,
\end{align}
and $\sin \psi$ has the same sign as $\sin(\phi+\phi_0)$.
The explicit expression of the corresponding polar field is then, in spherical coordinates:
\begin{widetext}
\begin{align}
\label{eq:explicit_Moebius_polar}
p_r=&\frac{\cos\theta \left(a_0 \cot \frac{\theta }{2}\left(a_0 \cot \frac{\theta }{2}+2 b_0 \cos (\phi +\phi_0)\right)+b_0^2-1\right)+2 \sin \theta  \left(a_0 \cot \left(\frac{\theta }{2}\right) \cos \phi_0+b_0 \cos \phi \right)}{1+b_0^2+a_0 \cot\frac{\theta }{2} \left(a_0 \cot\frac{\theta }{2}+2 b_0 \cos (\phi +\phi_0)\right)}~,\nonumber\\
p_{\theta}=&\frac{2 \cos\theta \left(a_0 \cot \left(\frac{\theta }{2}\right) \cos \phi_0+b_0 \cos \phi \right)-\sin \theta  \left(a_0 \cot \frac{\theta }{2} \left(a_0 \cot \frac{\theta }{2}+2 b_0 \cos (\phi +\phi_0)\right)+b_0^2-1\right)}{1+b_0^2+a_0 \cot \frac{\theta }{2} \left(a_0 \cot \frac{\theta }{2}+2 b_0 \cos (\phi +\phi_0)\right)}~,\nonumber\\
p_{\phi}=&\frac{2 a_0 \cot \left(\frac{\theta }{2}\right) \sin \phi_0-2 b_0 \sin \phi }{1+b_0^2+a_0 \cot \frac{\theta }{2} \left(a_0 \cot \frac{\theta }{2}+2 b_0 \cos (\phi +\phi_0)\right)}~.
\end{align}
\end{widetext}

The polarity field $\mathbf{p}$ satisfies, using Eq. \ref{eq:p_distance}:
\begin{align}
|\mathbf{p}-\mathbf{p}_{\infty}|^2=\frac{4\varepsilon^2}{|z'-z_c|^2+\varepsilon^2}
\end{align}
with $\mathbf{p}_{\infty}$ the polarity field at $z=0$, with stereographic projection $z_P=b_0$; $z'=1/\bar{z}$, $\varepsilon=a_0/(1+b_0^2)$ and $z_c=-\bar{a} b_0/(1+b_0^2)$. This relationship implies that $\mathbf{p}$ relaxes algebraically to $\mathbf{p}_{\infty}$ away from $z_c$ on a scale $\varepsilon$. Therefore, for $\varepsilon\ll 1$, the field variation is concentrated on a conical tube around $z'=z_c$. Since $|z_c|=\varepsilon b_0<\sqrt{\varepsilon}$, in that case the variation is also concentrated around $z'=0$, corresponding to the north pole. At the center of the conical tube, $\mathbf{p}=-\mathbf{p}_{\infty}$. Following Eq. \ref{eq:p_function_of_zp}, $\mathbf{p}_{\infty}$ has coordinates $(2b_0,0,b_0^2-1)/(1+b_0^2)$.

\subsubsection{Axisymmetric polar vector fields} 
\label{app:Axisymmetric_defects}
Axisymmetry around the axis $\mathbf{e}_z$ requires that $\alpha(\theta,\phi)=\alpha(\theta,0)$ and $\psi(\theta,\phi)=\psi(\theta,0)+\phi$. Using Eq. \ref{eq:explicit_alpha_psi}, these conditions are satisfied for $b_0=0$. Using Eq. \ref{eq_alpha_psi_linear_Moebius}, this results in the axisymmetric defects given by $\psi=\phi+\phi_0$  and $\alpha=2\arctan(
( \tan\frac{\theta}{2})/a_0)$ (Fig. \ref{fig_defects_categories}a-e); these solutions have been discussed for the case $a_0=1$ \cite{saupe1973disclinations}. These defects have the following expression for the polar field in cartesian coordinates:
\begin{align}
\label{eq:axisymmetric_defect_cartesian}
p_x=& \cos (\phi +\phi_0) \frac{2 a_0 \tan \left(\frac{\theta }{2}\right)}{a_0^2+\tan ^2\left(\frac{\theta }{2}\right)}\nonumber~,\\
p_y=& \sin (\phi +\phi_0) \frac{2 a_0 \tan \left(\frac{\theta }{2}\right)}{a_0^2+\tan ^2\left(\frac{\theta }{2}\right)}\nonumber~,\\
p_z=&\frac{2 a_0^2}{a_0^2+\tan ^2\left(\frac{\theta }{2}\right)}-1~.
\end{align}

For an axisymmetric defect given by Eq. \ref{eq:axisymmetric_defect_cartesian}, in the limit $a_0\rightarrow 0$, $p_z\rightarrow -1$ except in a region of size $a_0$ around $\theta=0$; where the polarity flips to $p_z=1$ at $\theta=0$.
In that limit, the polar field is uniform except in a small region of space around the axis of symmetry, and the net polarity reaches $\mathbf{P}=-\mathbf{e}_z$.

For a general M\"obius transformation with arbitrary $a,b,c$, only the defects with $b=c=0$ are axisymmetric around $\mathbf{e}_z$. Indeed a rotation around $\mathbf{e}_z$ of angle $\tilde{\phi}$ leads to the transformation $z\rightarrow e^{i \tilde{\phi}} z$, $z_P\rightarrow e^{i \tilde{\phi}} z_P$. Thus a defect described by $z_P=(az+b)/(cz+1)$ maps to a defect described by $z_P=(a'z+b')/(c'z+1)$ with $a'=a$, $b'=b e^{i \tilde{\phi}}$, $c'=e^{-i \tilde{\phi}} c$; so that invariance by rotation around $\mathbf{e}_z$ implies $b=c=0$ and arbitrary values of $a$.

\subsubsection{Invariance by rotation}
\label{app:invariance_by_rotation}
To look for further invariance by rotation, we note that a polar field $\mathbf{p}(\mathbf{X})$ is invariant by a rotation $\mathcal{R}$ if $\mathcal{R}[\mathbf{p}(\mathbf{X})]=\mathbf{p}(\mathcal{R}[\mathbf{X}])$. Since the rotation $\mathcal{R}$ is represented by the M\"obius transformation $z'=(\alpha z + \beta)/(-\bar{\beta} z+\bar{\alpha})$ with $|\alpha|^2+|\beta|^2=1$ (Eq.~ \ref{eq:rotation_matrix}), for a polar field described by $z_P=az+b_0$ with $b_0$ real positive, this condition leads to:
\begin{align}
\frac{\alpha z_P + \beta}{-\bar{\beta} z_P+\bar{\alpha}}=a \frac{\alpha z +\beta}{-\bar{\beta} z + \bar{\alpha}} + b_0
\end{align}
that must be satisfied for all $z$. Grouping terms in the numerator yields a second-order polynomial in $z$, whose coefficients must vanish. Canceling the term in $z^2$ in the polynomial, leads to the necessary condition for invariance by rotation:
\begin{align}
a \bar{\beta}((a-1)\alpha-b_0\bar{\beta})=0~.
\label{eq:rotinv}
\end{align}
For $a\neq0$, the condition \eqref{eq:rotinv} is satisfied by $\beta=0$ or $(a-1)\alpha-b_0\bar{\beta}=0$. For the trivial case $\beta=0$ and $\alpha=1$, the rotation $\mathcal{R}$ is the identity. Non-trivial cases are the following:
\begin{itemize}
\item $b_0=0$, $\beta=0$, $\alpha=e^{i\theta}$ with arbitrary $\theta$; corresponding to axisymmetric defects around the axis $\mathbf{e}_z$. 
\item $a=1$, $b_0=0$ corresponding to the radial hedgehog; any rotation with parameters $\alpha$ and $\beta$ leaves the defect invariant. 
\item $a=-1$ and $b_0=0$ corresponding to the hyperbolic hedgehog; with $\alpha=0$ and $\beta=e^{i\theta}$ with arbitrary $\theta$. In addition to axisymmetry around $\mathbf{e}_z$ as any case with $b_0=0$, all  rotations of angle $\pi$ around an axis contained in the $x,y$ plane leave the defect invariant.
\item $a=-1$ and $b_0\neq 0$ with  $\alpha =i  b_0/ \sqrt{4+b_0^2}$, $\beta=2i/ \sqrt{4+b_0^2}$, corresponding to a rotation of angle $\pi$ around an axis $\mathbf{n}$ contained in the plane $\mathbf{e}_x$, $\mathbf{e}_z$ ($\mathbf{n}=(1,0,b_0/2)$), using Eq. \ref{eq:C5}.
\end{itemize}

\subsubsection{Inversion symmetry}
\label{app:inversion_symmetry}

We then look for defects with an inversion center. The inversion symmetry sends $z$ to $-1/\bar{z}$ and $z_P$ to $-1/\bar{z}_P$.  
Defects invariant by inversion symmetry must satisfy for all $z$,
\begin{align}
-\frac{1}{\bar{z}_P}=-\frac{1}{\bar{a} \bar{z}  + b_0}=-\frac{a}{\bar{z}} + b_0 \nonumber\\
a b_0 z^2+(1-|a|^2+b_0^2)z-\bar{a}b_0=0
\end{align}
which imposes $b_0=0$, $|a|=1$, corresponding to the family of ``swirling" defects (Fig. \ref{fig_defects_categories}c).

\subsubsection{Mirror symmetry} 
\label{app:mirror_symmetry_relation}
We first consider the effect of a mirror reflection with respect to the plane $(\mathbf{e}_x,\mathbf{e}_z)$, which leads to the mapping $\phi\rightarrow -\phi$ and $\psi\rightarrow -\psi$, or following the stereographic projection, $z\rightarrow \bar{z}$, $z_P\rightarrow \bar{z}_P$.  The mirror reflection maps a defect $z_P=az+b_0$ to a defect:
\begin{align}
\bar{z}_P=a\bar{z}+b_0, \quad z_P=\bar{a} z + b_0
\end{align}
and thus it
maps a defect described by the parameters ($a$, $b_0$) to a defect ($\bar{a}$, $b_0$), corresponding to $\phi_0\rightarrow - \phi_0$.

As a result, defects with $a=\bar{a}$ (corresponding to $\phi_0=0$ or $\phi_0=\pi$) have a mirror symmetry with respect to the plane $(\mathbf{e}_x,\mathbf{e}_z)$ (Fig. \ref{fig_defects_categories}d,f,g).

We then consider  a mirror reflection with respect to the plane ($\mathbf{e}_x$, $\mathbf{e}_y$). It corresponds to the mapping $\theta\rightarrow \pi-\theta$, $\alpha\rightarrow \pi-\alpha$, which can be written in stereographic coordinates as $z \rightarrow 1/\bar{z}$, $z_P\rightarrow 1/\bar{z}_P$. Defects invariant with respect to this mirror reflection must respect for all $z$:
\begin{align}
\frac{1}{\bar{z}_P}= \frac{1}{\bar{a} \bar{z}+b_0}=   \frac{a}{\bar{z}}+b_0
\nonumber\\
b_0a z^2+(|a|^2+b_0^2-1)z+\bar{a}b_0=0
\end{align}
 leading to the condition for invariance  $b_0=0$, $|a|=1$ since $a=0$  does not correspond to a defect.

Defects with $a_0=1$, $b_0\neq 0$ are also invariant under a mirror reflection. Indeed, the rotation resulting in the mapping Eq. \ref{eq:transformation_one_over_a} maps a defect with $a_0=1$, $\phi_0$, $b_0$ to a defect with $a_0=1$, $-\phi_0$, $b_0$, effectively flipping the sign of $
\phi_0$. Composing this rotation with the mirror reflection with respect to the plane $(\mathbf{e}_x,\mathbf{e}_z)$ flips the sign of $\phi_0$ a second time, keeping the defect invariant. We find below that the corresponding improper rotation is a mirror reflection.

\subsubsection{Invariance with respect to improper rotations}
\label{app:improper_rotations}

We finally look for invariance by improper rotations. An improper rotation $\bar{\mathcal{R}}$ can be represented by the anti-holomorphic M\"obius transformation $z'=(\alpha\bar{z}+\beta)/(-\bar{\beta} \bar{z}+\bar{\alpha})$ with $|\alpha|^2+|\beta|^2=1$. It corresponds to a rotation of angle $\Omega$ around the axis along unit vector $\mathbf{n}$, followed by a mirror reflection with respect to the plane orthogonal to $\mathbf{n}$, where $\Omega$ and $\mathbf{n}$ are  given by:

\begin{align}
\label{alpha_beta_Omega_n_Improper}
\alpha=&\cos\frac{\Omega}{2}  ( i n_x - n_y),\nonumber\\~ \beta=&\sin\frac{\Omega}{2}-i n_z \cos\frac{\Omega}{2}~.
\end{align}
Changing the sign of $\alpha$, $\beta$ does not change the transformation.
Invariance of a defect described by $z_P=az+b_0$ by the improper rotation $\bar{\mathcal{R}}$  leads to the condition:
\begin{align}
\frac{\alpha \bar{z}_P + \beta}{-\bar{\beta} \bar{z}_P+\bar{\alpha}}=a \frac{\alpha \bar{z} +\beta}{-\bar{\beta} \bar{z} + \bar{\alpha}} + b_0 ~,\label{eq:improper}
\end{align}
which must be satisfied for all $z$. Proceeding as in Appendix \ref{app:invariance_by_rotation}, we obtain the necessary condition:
\begin{align}
\bar{a} \bar{\beta} \left((1-a) \alpha +b_0 \bar{\beta}\right)=0~.
\end{align}
Considering this condition as well as the other conditions imposed by Eq.~\eqref{eq:improper} we then find the following conditions for invariance under improper rotations:
\begin{itemize}
\item $a=1$, $b_0=0$, corresponding to the radial hedgehog, invariant under all improper rotations,
\item $a=\bar{a}$, $b_0=0$, $\beta=0$, $\alpha=e^{i\theta_{\alpha}}$ with arbitrary $\theta_{\alpha}$, corresponding to invariance with respect to mirror reflection with respect to planes containing $\mathbf{e}_z$,
\item $a=\bar{a}$,  $b_0\neq 0$, $\beta=0$, $\alpha=\pm 1$, corresponding to mirror symmetry with respect to the plane ($\mathbf{e}_x$, $\mathbf{e}_z$),
\item $|a|=1$, $a \neq 1$, $b_0=0$, $\alpha=0$, $\beta=e^{i\theta_\beta}$ with arbitrary $\theta_\beta$, corresponding to invariance under improper rotations of arbitrary angles around $\mathbf{e}_z$ (including a mirror reflection with respect to the  plane $(\mathbf{e}_x, \mathbf{e}_y)$, $\beta=\pm i$, and an inversion center, $\beta=1$).
\item $|a|=1$, $b_0\neq 0$: for $a \neq 1$, $\beta$ pure imaginary, $\alpha=-b_0 \overline{\beta}/(1-a)$, corresponding to invariance with respect to a mirror reflection with respect to a plane orthogonal to 
\begin{equation}
\mathbf{n}=\frac{(-b_0\sin(\frac{\phi_0}{2}), -b_0\cos(\frac{\phi_0}{2}), 2\sin(\frac{\phi_0}{2}))}{\sqrt{b_0^2+4 \sin^2(\frac{\phi_0}{2})}}~,
\end{equation}
using Eq. 
\ref{alpha_beta_Omega_n_Improper}. For $a=1$ this plane becomes $\mathbf{e}_x$, $\mathbf{e}_z$ plane as in the case $a=\bar{a}$, $b_0\neq 0$.
\end{itemize}

For $a=-1$, $b_0\neq 0$, two of these solutions combine and there are two mirror reflections leaving the defect invariant, with respect to the plane $(\mathbf{e}_x, \mathbf{e}_z)$ and to the plane orthogonal to the direction $(-b_0, 0, 2)$. Likewise for $a=-1$, $b_0=0$ (hyperbolic hedgehog), there is invariance by mirror reflections with respect to planes containing $\mathbf{e}_z$ and under improper rotations of arbitrary angles around $\mathbf{e}_z$.

\subsubsection{Surface defects of the projected tangent field}
\label{app:Moebius_surface_defects}

Here we discuss surface topological defects of the projected field $\mathbf{p}_{||}=\mathbf{p}-p_r \mathbf{e}_r$ on the surface of the sphere. The center of these defects is at the point where $\mathbf{p}_{||}=0$. The points where the norm of the tangential field vanishes are obtained by solving $\mathbf{p}(\theta,\phi)=\mathbf{e}_r$ or $\mathbf{p}(\theta,\phi)=-\mathbf{e}_r$. The first condition corresponds to fixed points of the M\"obius transformation $z_P=z$, while the second condition correspond to the M\"obius transformation sending a point to its antipodal position on the sphere, $z\bar{z}_P=-1$. Therefore, the locations of the surface defects can be found by solving either of the two equations:
\begin{align}
z= &az+b_0~, \label{eq:fixedpointMoebius} \\
-\frac{1}{\bar{z}}=&a z + b_0~ \label{eq:antipodalpointMoebius}~.
\end{align}
$z=\infty$ is always solution of Eq. \ref{eq:fixedpointMoebius} in $\mathbb{C}_{\infty}$, corresponding to a surface defect located at the north pole. This result is a consequence of the restriction of M\"obius transformations to affine transformations (Eq. \ref{eq:Moebius_subset}).

For $a=1$, either there is no second solution of Eq. \ref{eq:fixedpointMoebius} (case $b_0\neq 0$), or all values of $z$ are solutions (case $b_0=0$), corresponding to the radial hedgehog defect, where the tangent field $\mathbf{p}_{||}$ vanishes. 

For $a\neq 1$, a second solution for Eq. \ref{eq:fixedpointMoebius} is given by
\begin{align}
z=\frac{b_0}{1-a}~,
\end{align}
which corresponds to a position on the sphere $(\theta,\phi)$ with $\tan \phi=a_0\sin\phi_0/(1-a_0 \cos\phi_0)$, $\tan \theta/2=\sqrt{1-2 a_0 \cos\phi_0 +a_0^2}/b_0$.

For $b_0=0$, the solutions of Eq. \ref{eq:antipodalpointMoebius} exist for $\phi_0=\pi$  and are given by $z= e^{i \delta}/\sqrt{a_0}$, $0\leq\delta <2\pi$, corresponding to a circle of radius $1/\sqrt{a_0}$ in the complex plane. This case includes the hyperbolic hedgehog and corresponds to a circular line on the sphere where the tangent field vanishes.

For $b_0\neq 0$, the solutions of Eq. \ref{eq:antipodalpointMoebius} read:
\begin{align}
z=&\frac{e^{-i \phi_0} }{2 a_0 b_0}
\left[-2 i a_0 \sin \phi_0 -b_0^2\right.\nonumber\\
&\left.\pm \sqrt{b_0^4-4 a_0 \left(a_0 \sin ^2\phi_0+ b_0^2 \cos \phi_0\right)}\right]~,
\end{align}
Using the fact that $a_0>0$, we find that they exist for:
\begin{align}
b_0^2\geq 2a_0 (\cos\phi_0+1).
\end{align}

Overall, the following cases can be distinguished:
\begin{itemize}
\item For $a=1$, $b_0=0$ (radial hedgehog), the tangent field vanishes.
\item For $a=1$, $0<b_0\leq 2$, a single surface defect of charge $+2$ appears at the north pole. For $b_0=2$, a second point where the tangent field vanishes does not carry a topological charge.
\item For $a=1$, $b_0> 2$, there are three surface defects, one of them the north pole. 
\item For $a\neq 1$, $b_0=0$, there are two surface defects at the north and south poles. In addition for $\phi_0=\pi$, a domain wall emerges along one circle of latitude. This case includes the hyperbolic hedgehog, $a=-1$ and $b_0=0$.
\item For $a\neq 1$, $0<b_0^2\leq 2a_0 (\cos\phi_0+1)$, there are two surface defects, one of them at the north pole. For $a\neq 1$, $b_0^2=2a_0 (\cos\phi_0+1)$, a third point where the tangent field vanishes does not carry a topological charge.
\item  For $a\neq 1$, $b_0^2>2a_0 (\cos\phi_0+1)$, there are four surface defects, one of them at the north pole.
\end{itemize}

\section{Active flow generated by 3D defect}
\label{appendix:active_flow}
\subsection{Vectorial spherical harmonics}
\label{appendix:VSH}

We use the following notations for vectorial spherical harmonics \cite{barrera1985vector}:
\begin{align}
\mathbf{Y}_{ \ell m}=&Y_{\ell m} \mathbf{e}_r~,\\
\boldsymbol{\psi}_{\ell m} =& (\partial_{\theta} Y_{\ell m}) \mathbf{e}_{\theta}  +\frac{1}{\sin\theta} ( \partial_{\phi} Y_{\ell m}) \mathbf{e}_{\phi} ~,\label{eq:psi_lm_definition}\\
\boldsymbol{\phi}_{\ell m} = &-\frac{1}{\sin\theta} ( \partial_{\phi} Y_{\ell m})  \mathbf{e}_{\theta}   +( \partial_{\theta} Y_{\ell m})  \mathbf{e}_{\phi}~ \label{eq:phi_lm_definition}.
\end{align}
with $Y_{\ell m}$ the scalar spherical harmonics of degree $\ell$ and order $m$, and $\mathbf{e}_r$, $\mathbf{e}_{\theta}$, $\mathbf{e}_{\phi}$ is the orthonormal basis associated to spherical coordinates. Vectorial spherical harmonics satisfy $\boldsymbol{\psi}_{00} =\boldsymbol{\phi}_{00} =0$. They obey the orthogonality rules:
\begin{align}
\label{eq:VSH_orthogonality}
\int_{\mathcal{S}} d\Omega \mathbf{Y}_{\ell m}\cdot \overline{\mathbf{Y}}_{\ell 'm'}=&\delta_{\ell\ell'} \delta_{mm'}~,\nonumber\\
\int_{\mathcal{S}} d\Omega \boldsymbol{\psi}_{\ell m}\cdot \overline{\boldsymbol{\psi}}_{\ell 'm'}=&\ell (\ell+1)\delta_{\ell\ell'} \delta_{mm'}~,\nonumber\\
\int_{\mathcal{S}} d\Omega \boldsymbol{\phi}_{\ell m}\cdot \overline{\boldsymbol{\phi}}_{\ell'm'}=&\ell (\ell +1)\delta_{\ell\ell '} \delta_{mm'}~,\nonumber\\
\int_{\mathcal{S}} d\Omega \mathbf{Y}_{\ell m}\cdot \overline{\boldsymbol{\psi}}_{\ell 'm'}=&0~,\nonumber\\
\int_{\mathcal{S}} d\Omega \mathbf{Y}_{\ell m}\cdot \overline{\boldsymbol{\phi}}_{\ell 'm'}=&0~,\nonumber\\
\int_{\mathcal{S}} d\Omega \boldsymbol{\phi}_{\ell m}\cdot \overline{\boldsymbol{\psi}}_{\ell 'm'}=&0~,
\end{align}
with $d\Omega =\sin\theta d\theta d\phi$, and $\mathcal{S}$ denotes the unit sphere.

The scalar and vectorial spherical harmonics also satisfy the following useful identities:
\begin{align}
r^2\Delta Y_{\ell m}=&-\ell(\ell+1) Y_{\ell m}~,\label{eq:Delta_Y_scalar}\\
r^2 \Delta \mathbf{Y}_{\ell m}=&-(2+\ell(\ell+1))\mathbf{Y}_{\ell m}+2\bm{\psi}_{\ell m}~,\label{eq:Delta_Y_vector}\\
r^2 \Delta \boldsymbol{\psi}_{\ell m}=&\ell(\ell+1) (2\mathbf{Y}_{\ell m}-\boldsymbol{\psi}_{\ell m} )~,\label{eq:Delta_Psi_vector}\\
r^2 \Delta \boldsymbol{\phi}_{\ell m}=&-\ell(\ell+1)\boldsymbol{\phi}_{\ell m}~.\label{eq:Delta_Phi_vector}
\end{align}
with $\Delta$ the scalar or vector Laplace operator.

\subsection{Flow solution}

\subsubsection{General solution}
Here we describe a method to calculate the flow solving Eq. \ref{eq:force_balance_equation}. We define the nematic order parameter $q_{\alpha\beta}=p_\alpha p_\beta-\frac{\delta_{\alpha\beta}} 3$. Using the properties that $\mathbf{p}$ does not depend on $r$ and that $|\mathbf{p}|=1$, its gradient $f^a_{\beta}=\partial_{\alpha}q_{\alpha\beta}$ 
can be written as: 
\begin{align}
\label{eq:fa_components}
f^a_r=&\frac{1}{r}\left[3p_r^2-1+p_{\theta} \partial_{\theta}p_r +\frac{p_{\phi}}{\sin\theta} \partial_{\phi} p_r\right.\nonumber\\
&\left.+p_r\left(\partial_{\theta} p_{\theta}+(\cot \theta)  p_{\theta}+\frac{\partial_{\phi}p_{\phi}}{\sin\theta} \right)\right]~,\nonumber\\
f^a_{\theta}=&\frac{1}{r}\left(p_{\theta} \left(2 \partial_{\theta} p_{\theta}+\frac{\partial_{\phi} p_\phi}{\sin\theta} \right)\right.\nonumber\\
&\left.+p_{\phi} \left(\frac{\partial_{\phi} p_{\theta}}{\sin\theta} -(\cot\theta ) p_{\phi}\right)+(\cot\theta)  p_{\theta}^2+3 p_{\theta} p_r\right)~,\nonumber\\
f^a_{\phi}=&\frac{1}{r}\left[\partial_{\theta} (p_{\theta} p_{\phi})+p_{\phi}\left(3 p_r +2( \cot\theta) p_{\theta}+\frac{2\partial_{\phi} p_{\phi}}{\sin\theta} \right)\right]~.
\end{align}
The vector $\mathbf{f}^a$ then admits the decomposition in spherical harmonics:
\begin{align}
\mathbf{f}^a= \frac{1}{r} \sum_{\ell\geq 0}\sum_{m=-\ell}^{\ell} [f^{a,r}_{\ell m} \mathbf{Y}_{\ell m} + f^{a,1}_{\ell m} \boldsymbol{\psi}_{\ell m} + f^{a,2}_{\ell m} \boldsymbol{\phi}_{\ell m}]~,
\end{align}
where the factor $1/r$ has been introduced for convenience. $f_{\ell m}^{a,1}$ and $f_{\ell m}^{a,2}$ are only defined for $\ell>0$. As we consider polarity fields which do not depend on $r$, the coefficients $f^{a,r}_{\ell m}$, $f^{a,1}_{\ell m}$ and $f^{a,2}_{\ell m}$ do not depend on $r$.
 Because of the orthogonality rules (Eq. \ref{eq:VSH_orthogonality}), the dimensionless coefficients $f_{\ell m}^{a,r}$, and $f_{\ell m}^{a,1}$, $f_{\ell m}^{a,2}$ for $\ell>0$, are given by:
\begin{align}
f_{\ell m}^{a,r}=& \int_0^\pi d\theta \int_0^{2\pi} d\phi \sin\theta (r \mathbf{f}^a) \cdot \bar{\mathbf{Y}}_{\ell m} ~,\label{eq:projection_fa_r}\\ 
f_{\ell m}^{a,1}=&\frac{1}{\ell (\ell +1)}  \int_0^\pi d\theta \int_0^{2\pi} d\phi \sin\theta (r \mathbf{f}^a) \cdot \bar{\boldsymbol{\psi}}_{\ell m}~, \\
f_{\ell m}^{a,2}=&\frac{1}{\ell (\ell+1)}  \int_0^\pi d\theta \int_0^{2\pi} d\phi \sin\theta (r \mathbf{f}^a) \cdot \bar{\boldsymbol{\phi}}_{\ell m} \label{eq:projection_fa_phi} ~.
\end{align}
We could not find a simple analytical expression for these coefficients for all values of $a_0$, $\phi_0$, $b_0$.

The velocity field and the pressure can be decomposed in vectorial and scalar spherical harmonics:
\begin{align}
\mathbf{v}=& \sum_{\ell,m} [v_{\ell m}^r(r)\mathbf{Y}_{\ell m}  + v^{1}_{\ell m}(r)  \boldsymbol{\psi}_{\ell m}+ v^{2}_{\ell ,m}(r) \boldsymbol{\phi}_{\ell m}]~,\label{eq:v_VSH_decomposition}\\
P=&\sum_{\ell,m} P_{\ell m}(r)Y_{\ell m}~,
\end{align}
where $v_{\ell m}^1$ and $v_{\ell m}^2$ are only defined for $\ell>0$.
Using this decomposition, the incompressibility condition reads, using Eq. \ref{eq:Delta_Y_scalar}:
\begin{align}
\label{eq_incompressibility}
\frac{ d v^r_{\ell m}}{dr} + \frac{2}{r} v^r_{\ell m}-\frac{\ell (\ell +1)}{r} v^1_{\ell m}=0,
\end{align}
and the force balance equation \ref{eq:force_balance_equation} gives for $\ell>0$:
\begin{align}
\left[\Delta_r  - \frac{2+\ell(\ell+1)}{r^2}\right] v_{\ell m}^r+\frac{2}{r^2} \ell (\ell +1)  v^{1}_{\ell m}=\nonumber\\
\frac{d}{dr}\frac{P_{\ell m}}{\eta} -\frac{\zeta}{r \eta} f^{a,r}_{\ell m} ~,\label{eq:force_balance_1}\\
\left[\Delta_r -\frac{\ell (\ell +1)}{r^2}\right] v_{\ell m}^1 + \frac{2}{r^2} v_{\ell m}^r = \frac{1}{r}\frac{P_{\ell m}}{\eta}-\frac{\zeta}{r\eta} f^{a,1}_{\ell m}  \label{eq:force_balance_2}~,\\
\left[\Delta_r -\frac{\ell (\ell +1)}{r^2}\right] v_{\ell m}^2=-\frac{\zeta}{r\eta} f^{a,2}_{\ell m}\label{eq:vlm_2}~,
\end{align}
and for $\ell=m=0$:
\begin{align}
\label{eq:force_balance_ell_zero}
\left[\Delta_r  - \frac{2}{r^2}\right] v_{00}^r=&\partial_r \frac{P_{00}}{\eta} -\frac{1}{r} \frac{\zeta f^{a,r}_{00}}{\eta}=0~,
\end{align}
with $\Delta_r = d^2/dr^2 + \frac{2}{r} d/dr$, and where we have used Eqs. \ref{eq:Delta_Y_vector}-\ref{eq:Delta_Phi_vector}. 
For $\ell=m=0$, the last equality arises from the incompressibility condition, Eq. \ref{eq_incompressibility}.

For $\ell \neq 0$, combining Eq. \ref{eq:force_balance_1} and \ref{eq:force_balance_2} to eliminate the pressure, and eliminating $v_{\ell m}^1$ using the incompressibility condition \ref{eq_incompressibility}, gives a differential equation for $v^r_{\ell m}$:
\begin{align}
\label{eq:vr}
r^4 \frac{ d^4 v^r_{\ell m}}{dr^4}  +8 r^3  \frac{d^3 v^r_{\ell m}}{d r^3} -2(\ell^2+\ell-6) r^2 \frac{d^2 v^r_{\ell m}}{d r^2}  \nonumber\\
-4 \ell (\ell +1) r \frac{ d{v^r_{\ell m}}}{dr}  + \ell (\ell +1)(\ell ^2+\ell -2) v^r_{\ell m} \nonumber\\= \ell (\ell +1)\frac{\zeta f^{a,r}_{\ell m} r}{\eta}~.
\end{align}
Solving Eqs. \ref{eq:vr} for each mode $\ell$ (and Eq. \ref{eq_incompressibility} for $\ell=0$) gives linear combinations of terms in $r^{n}$ with $n$ positive or negative integers that depend on $\ell$, and terms in $r\log r$:
\begin{align}
\label{eq:general_solution_vr}
v^r_{00}=&A_{00} r^{-2}\nonumber ~,\\
v^r_{1m}=&A_{1m} r ^{-3} + B_{1m} r^{-1} +C_{1m} r^2 +D_{1m}- \frac{r}{4} \frac{ \zeta f^{a,r}_{1m}}{\eta}\nonumber ~,\\
v^r_{2m}=&A_{2m} r ^{-4} + B_{2m} r^{-2} +C_{2m} r^3 +D_{2m}r + \frac{r}{150}\frac{ \zeta f^{a,r}_{2m}}{\eta } \nonumber\\
&- \frac{1}{5} r\ln r \frac{\zeta f^{a,r}_{2m}}{\eta}\nonumber ~,\\
v^r_{\ell m}=&A_{\ell m} r^{-\ell-2} + B_{\ell m} r^{-\ell} +C_{\ell m} r^{\ell +1}+D_{\ell m}r^{\ell -1}\nonumber\\
&+\frac{r  }{\ell(\ell+1)-6} \frac{ \zeta f^{a,r}_{\ell m}}{\eta}, \ell\geq 3~,
\end{align}
where $A$, $B$, $C$, $D$ are integration constants. 
An expression for $v_{\ell m}^1$ follows from Eq. \ref{eq_incompressibility}, and an expression for $v_{\ell m}^2$ can be found from Eq. \ref{eq:vlm_2}:
\begin{align}
\label{eq:general_solution_v2}
v^2_{1m}=&E_{1m} r^{-2}+ F_{1m} r  + \frac{\zeta f^{a,2}_{1m} }{\eta }\left( \frac{r}{9}-\frac{1}{3} r \ln r \right)\nonumber \\
v^2_{\ell m}=&E_{\ell m} r^{-\ell-1}+ F_{\ell m}  r^{\ell} +\frac{ r}{\ell(\ell+1)-2} \frac{\zeta f^{a,2}_{\ell m}}{\eta} , \ell \geq 2~,
\end{align}
with integration constants $E$ and $F$.

\subsubsection{Flow with vanishing velocity at inner and outer boundary}
\label{appendix:subsec:flow_vanishing_velocity}
Using the previous values of the velocity field, we obtain the flow profile by imposing the boundary conditions: the velocity vanishes at the outer boundary of the spherical domain, $r=R$ and at an inner spherical boundary $r=R_c$. We then take the limit $R_c\rightarrow 0$. The solution for the flow is:
\begin{widetext}
\begin{align}
\label{eq:flow_solution}
\frac{\mathbf{v}}{v_0}=
&\frac{1}{10}\left(\bar{r}^3-\bar{r} - 2 \bar{r} \ln \bar{r} \right) \sum_{m=-2}^{2} f^{a,r}_{2m} Y_{2m} \mathbf{e}_r+ \sum_{\substack{\ell \neq 2\\\ell\geq 1}} \sum_{m=-\ell}^{\ell} \frac{1}{\ell+3} \left[\frac{ 1}{2 } \bar{r}^{\ell+1}- \frac{\ell}{2(\ell-2)} \bar{r}^{\ell -1}+\frac{\bar{r}}{(\ell-2)}\right]
f^{a,r}_{\ell m} Y_{\ell m} \mathbf{e}_r \nonumber\\
&+\frac{1}{6}\left[  \frac{\bar{r}^3}{2}-\frac{\bar{r}}{2} - \frac{3}{5} \bar{r} \ln\bar{r} \right]\sum_{m=-2}^{2}  f^{a,r}_{2m} \boldsymbol{\psi}_{2m}+ \sum_{\substack{\ell \neq 2\\\ell\geq 1}}  \sum_{m=-\ell}^{\ell} \frac{1}{\ell(\ell+1)}\left[\frac{1}{2 } \bar{r}^{\ell+1}- \frac{\ell(\ell+1)}{2(\ell-2)(\ell+3)} \bar{r}^{\ell -1}+\frac{3 \bar{r} }{\ell(\ell+1)-6}\right]  f^{a,r}_{\ell m} \boldsymbol{\psi}_{\ell m}\nonumber\\
& -\frac{1}{3} \bar{r} \ln\bar{r}  \sum_{m=-1}^{1}  f^{a,2}_{1m} \boldsymbol{\phi}_{1m}+ \sum_{\ell \geq 2} \sum_{m=-\ell}^{\ell} \frac{1}{\ell(\ell+1)-2} \left(\bar{r}-\bar{r}^{\ell}\right)  f^{a,2}_{\ell m}  \boldsymbol{\phi}_{\ell m}~,
\end{align}
\end{widetext}
with $v_0=\zeta R/\eta$ the reference velocity and $\bar{r}=r/R$. 

In the limit $R_c\rightarrow 0$, the velocity at $r=0$ does not vanish. We find, starting from Eq. \ref{eq:flow_solution} in the limit $r\rightarrow 0$:
\begin{align}
\mathbf{v}(\mathbf{r}=0)=
&\frac{R\zeta}{8\eta} \sum_{-1\leq m\leq 1}
f^{ar}_{1 m}  (Y_{1 m} \mathbf{e}_r +\boldsymbol{\psi}_{1 m})\nonumber\\
=&\frac{R\zeta}{8\eta}  \left(\int_{\mathcal{S}} d\Omega (r \mathbf{f}^a) \cdot \sum_{-1\leq m\leq 1} \bar{\mathbf{Y}}_{1 m} \right) \nonumber\\
&\otimes(Y_{1 m} \mathbf{e}_r +\boldsymbol{\psi}_{1 m})\nonumber\\
=&\frac{3 \zeta R}{32 \pi\eta }   \int_{\mathcal{S}} d\Omega ((r \mathbf{f}^a)\cdot \mathbf{e}_r)\mathbf{e}_r  \nonumber\\
=&\frac{3\zeta R}{32\pi\eta }  \ \int_{\mathcal{S}} d\Omega\left[3p_r^2-1+ \partial_{\theta}(p_r p_{\theta}) \right.\nonumber\\
&\left.+\frac{1}{\sin\theta} \partial_{\phi} (p_r p_{\phi})+\cot \theta p_r p_{\theta} \right] \mathbf{e}_r \nonumber\\
=&\frac{3 \zeta R}{32\pi\eta }   \int_{\mathcal{S}} d\Omega p_r \left(4 p_r  \mathbf{e}_r -  \mathbf{p}\right)~.
\end{align}
where we have used Eq. \ref{eq:projection_fa_r} in the second line, Eq. \ref{eq:fa_components} in the 4th line, and integration by part together with $\int_{\mathcal{S}} d\Omega \mathbf{e}_r=0$ in the last line.

We define the effective solid-body rotation of the flow $\boldsymbol{\Omega}^{\rm flow}$ as follows:
\begin{align}
L_{\alpha}=&I_{\alpha\beta} \Omega^{\rm flow}_{\beta}~,\\
\mathbf{L}=&\int_{\mathcal{V}} dV \mathbf{X}\times \mathbf{v}~,\\
I_{\alpha\beta}=&\int_{\mathcal{V}} dV [|\mathbf{X}|^2 \delta_{\alpha\beta} - X_{\alpha} X_{\beta}]~,
\end{align}
with $\mathbf{I}$ the unit-mass density tensor of inertia of $\mathcal{V}$, and $\mathbf{L}$ the unit-mass density total angular momentum of the fluid within the volume $\mathcal{V}$.

We find $I_{\alpha\beta}=\frac{8\pi R^5}{15} \delta_{\alpha \beta}$ and
\begin{align}
L_{\alpha}=& \int_0^R dr \int_{\mathcal{S}} d\Omega r^3 [\mathbf{e}_r \times \mathbf{v}]_{\alpha}\nonumber\\
=&\sum_{\ell }\sum_{m=-\ell}^{m=\ell}\int_0^R dr \int_{\mathcal{S}} d\Omega r^3  [ v^{1}_{\ell m} \boldsymbol{\phi}_{\ell m} - v^{2}_{\ell m}\boldsymbol{\psi}_{\ell m}]_{\alpha}~,
\end{align}
where we have used Eq. \ref{eq:v_VSH_decomposition} and the relations $\mathbf{e}_r \times \boldsymbol{\psi}_{\ell m}=\boldsymbol{\phi}_{\ell m}$ and $\mathbf{e}_r \times \boldsymbol{\phi}_{\ell m}=-\boldsymbol{\psi}_{\ell m}$, which follow from the definitions in Eqs. \ref{eq:psi_lm_definition} and \ref{eq:phi_lm_definition}. Further using the vectorial spherical harmonic integral relations:
\begin{align}
\int_{\mathcal{S}} d\Omega  \boldsymbol{\phi}_{\ell m}=&0~,\\
\int_{\mathcal{S}} d\Omega  \boldsymbol{\psi}_{\ell m}=&4\sqrt{\frac{\pi}{3}} \delta_{\ell 1}\left[\delta_{m0} \mathbf{e}_z\right.\nonumber\\
&\left.- \frac{\mathbf{e}_x+i \mathbf{e}_y }{\sqrt{2}} \delta_{m1} + \frac{\mathbf{e}_x-i \mathbf{e}_y }{\sqrt{2}} \delta_{m,-1} \right]~,
\end{align}
and the flow solution Eq. \ref{eq:flow_solution}, one obtains:
\begin{align}
   \boldsymbol{\Omega}^{\rm flow}=&-\sqrt{\frac{1}{3\pi }}\frac{\zeta}{ 10\eta}  \left[   f^{a,2}_{10} \mathbf{e}_z \right.\nonumber\\
   &\left.-\frac{1}{\sqrt{2}}  f^{a,2}_{11}(\mathbf{e}_x + i \mathbf{e}_y)+  \frac{1}{\sqrt{2}}  f^{a,2}_{1,-1}  (\mathbf{e}_x - i \mathbf{e}_y)  \right]~,\nonumber\\
   =&\frac{\zeta}{ 40\pi \eta} \int_{\mathcal{S}} d\Omega  \mathbf{e}_r  \times (r \mathbf{f}^a)~.
\end{align}
Using the explicit expression for the force density $\mathbf{f}^a$ (Eq. \ref{eq:fa_components}) and performing integrations by parts, one finds that:
\begin{align}
\boldsymbol{\Omega}^{\rm flow}
=&\frac{3 \zeta}{ 40\pi \eta} \int_{\mathcal{S}} d\Omega p_r \mathbf{e}_r \times \mathbf{p}~.
\end{align}

\section{Projection of polarity dynamic equations}
\label{appendix:proj_polarity_eq}

In this Appendix we discuss the projection of polarity dynamic equations on the space of affine M\"obius transformations with real constant coefficient. 

\subsection{Projection of dynamic equations}
The polarity dynamic equation \ref{Dynamic_equation_polarity} can be rewritten:
\begin{align}
\label{eq:p_dynamic_appendix}
\partial_t p_{\alpha} = &\frac{K}{\gamma} \left[\Delta p_{\alpha}- p_{\alpha} p_{\gamma} \Delta p_\gamma \right]- v_{\gamma} \partial_{\gamma} p_{\alpha} -\omega_{\alpha\beta} p_{\beta} \nonumber\\
&+ \nu [v_{\alpha\beta} p_{\beta} -p_{\gamma} p_{\beta}v_{\gamma\beta} p_{\alpha}]~,
\end{align}
where the expression for the Lagrange multiplier $\lambda$ has been found from the condition $p_{\alpha}\partial_t p_{\alpha}=0$. For convenience, we rewrite the polarity equation as:
\begin{align}
\label{eq:dtp_simpler}
\partial_t p_{\alpha} = &\frac{K}{\gamma}  G_{\alpha}[\mathbf{p}]+\frac{\zeta}{\eta} F_{\alpha}[\mathbf{p}]~,
\end{align}
where we defined the two functionals $G_{\alpha}[\mathbf{p}]=\Delta p_{\alpha}- p_{\alpha} p_{\gamma} \Delta p_\gamma$ and $\mathbf{F}(\mathbf{p})$, which captures the remaining terms on the right-hand-side of Eq. \ref{eq:p_dynamic_appendix}, proportional to the velocity field obtained from Eq. \ref{eq:force_balance_equation}. 

In the small activity limit $\epsilon\equiv\zeta\gamma R^2/(\eta K)\rightarrow 0$ with $R$ the system size, the solutions $\mathbf{p}^*$ of $G_{\alpha}(\mathbf{p}^*) =0$, of topological charge $1$ and invariant with respect to $r$, are given by Eq. \ref{eq:app_general_solution}. They form a six-dimensional manifold $\mathbf{m}\rightarrow \mathbf{p}^*(\mathbf{X}; \mathbf{m})$ in the space of polarity fields $\mathbf{p}(\mathbf{X})$, indexed by a vector  $\mathbf{m}=\{a,b,c\}$ in the 6-dimensional space of coordinates $m=a$, $b$, $c$, where we have imposed here $d=1$. The tangent vectors $\mathbf{e}_m$ on the manifold and the associated metric $g_{mn}$ are defined by:
\begin{align}
\mathbf{e}_m =\partial_m \mathbf{p}^*, g_{mn} =\langle \mathbf{e}_m, \mathbf{e}_n\rangle~,
\end{align}
where the scalar product between two vector fields $\mathbf{p}(\mathbf{X})$, $\mathbf{q}(\mathbf{X})$ within a spherical domain of radius $R$, is defined as:
\begin{align}
 \langle \mathbf{p},\mathbf{q}\rangle=\int_0^{R} r^2 dr \int_0^{\pi} d\theta \int_0^{2\pi} d\phi \sin\theta \mathbf{p}(r,\theta,\phi)\cdot\mathbf{q}(r,\theta,\phi)~.
 \end{align}

We now consider the dynamics in the limit of small activity $|\epsilon |\ll 1$. We write the polarity field as a component on the manifold $\mathbf{p}^*(\mathbf{X}; \mathbf{m})$ and a small component normal to the manifold, $\mathbf{p}_{\perp}(\mathbf{X})$:
\begin{align}
\label{eq:def_p_perturbation}
\mathbf{p}(\mathbf{X})= \mathbf{p}^*(\mathbf{X}; \mathbf{m}) +\mathbf{p}_{\perp}(\mathbf{X});
\end{align}
with the condition $\langle \mathbf{p}_{\perp}, \mathbf{e}_m\rangle=0$. The constraint $|\mathbf{p}|^2=1$ also imposes that for small deviations $\mathbf{p}_{\perp}$ which are considered here, $\mathbf{p}_{\perp}\cdot \mathbf{p}^*=0$.
$\mathbf{p}$, $\mathbf{p}^*$ and $\mathbf{p}_{\perp}$ also satisfy Neumann boundary conditions at the boundary of the spherical domain, $\partial_r \mathbf{p}|_{r=R}=\partial_r \mathbf{p}^*|_{r=R}=\partial_r \mathbf{p}_{\perp}|_{r=R}=0$.

We now discuss the fast relaxation of the  perturbation $\mathbf{p}_{\perp}$ in the ``hydrodynamic" limit where $|\epsilon|\ll 1$. Plugging Eq. \ref{eq:def_p_perturbation} into Eq. \ref{eq:dtp_simpler}, we find
\begin{align}
\label{eq:dta_intermediate}
\tau \frac{d m}{dt} \mathbf{e}_m + \tau \partial_t \mathbf{p}_{\perp}\simeq \mathcal{L}_{\mathbf{m}} [\mathbf{p}_{\perp} ]+ \epsilon \mathbf{F}( \mathbf{p}^*(\mathbf{X}; \mathbf{m}) ),
\end{align}
where we have introduced the timescale $\tau=\gamma R^2/K$, the contribution of $\mathbf{p}_\perp$ within $\mathbf{F}$ has been neglected (self-consistently, we find later that $\mathbf{p}_\perp$ is of order $\epsilon$), and the linear operator $\mathcal{L}_\mathbf{m}$ is given by
\begin{align}
\mathcal{L}_{ \mathbf{m}} [p_{\alpha} ]=& R^2[\Delta p_{\beta} (\delta_{\alpha\beta}-p_{\alpha}^*( \mathbf{m})p_{\beta}^*( \mathbf{m}))\nonumber\\
&- p_{\beta} (p^*_{\gamma}\Delta p^*_{\gamma} \delta_{\alpha\beta} + p_{\alpha}^*\Delta p_{\beta}^*)(\mathbf{m})] ~.
\end{align}
Since $G_{\alpha}[\mathbf{p}^*(\mathbf{m})]=0$ for all values of $\mathbf{m}$, one also has $\mathcal{L}_{m} [\mathbf{e}_m]=0$.  The operator $\mathcal{L}_\mathbf{m}$ is self adjoint with respect to the scalar product $\langle\cdot,\cdot\rangle$ in the space of polarity fields $\mathbf{p}_{\perp}(\mathbf{X})$ orthogonal to $\mathbf{p}^*$. Therefore, one can construct an orthonormal basis of eigenvectors of $\mathcal{L}_\mathbf{m}$ spanning that space. The vectors $\mathbf{e}_m$ span the kernel of $\mathcal{L}_\mathbf{m}$ (see below) and the tangent space of the manifold; we denote by $\mathbf{n}_{k}$ an (infinite) set of orthonormal vectors indexed by the integer $k$, which are eigenvectors of $\mathcal{L}_\mathbf{m}$, normal to $\mathbf{e}_m$, spanning the space normal to the manifold. Thus,
\begin{align}
\mathcal{L}_\mathbf{m} \mathbf{n}_{k}=-\lambda_{k}(\mathbf{m}) \mathbf{n}_{k}~,
\end{align}
with $\lambda_{k}(\mathbf{m})> 0$. Stability of the energy minima indeed imposes that $\lambda_{k}(\mathbf{m}) \geq 0$; the form of Eq. \ref{eq:F_rewritten} further excludes that $\lambda_{k}(\mathbf{m})=0$. Indeed, writing $z_P=z_P^*+\delta z_P$ with $z_P^*$ a M\"obius transformation, the variation to second order of $F$ around $z_P^*$ is a positive definite quadratic form in $\partial_r \delta z_P$ and $\partial_{\bar{z}} \delta z_P$. Thus, it vanishes only if $\partial_r \delta z_P=\partial_{\bar{z}} \delta z_P=0$, in which case $z_P^*+\delta z_P$ is a M\"obius transformation, so only when $\delta z_P$ lies within the tangent plane of the manifold.

Projecting Eq. \ref{eq:dta_intermediate} on the tangent and normal spaces, and using that $\mathcal{L}_\mathbf{m}$ is self-adjoint, we find
\begin{align}
g_{mn} \tau \frac{dn}{dt}+\tau  p_{\perp}^k \Gamma_{nkm} \frac{d n}{dt}
=&\epsilon \langle \mathbf{F}(\mathbf{p}^*(\mathbf{m})) , \mathbf{e}_m\rangle~,\label{eq:parr_p_slow_relaxation}\\
\tau \partial_t p_{\perp}^k+\tau p_{\perp}^l \bar{\Gamma}_{nlk}  \frac{dn}{dt}=&-\lambda_{k}(\mathbf{m}) p_\perp^k\nonumber\\
&  + \epsilon \langle \mathbf{F}(\mathbf{p}^*(\mathbf{m})) , \mathbf{n}_k\rangle~,
\label{eq:perp_p_fast_relaxation}
\end{align}
where $\Gamma_{nkm}=\langle \partial_n \mathbf{n}_k,\mathbf{e}_m\rangle$, $\bar{\Gamma}_{nlk}=\langle \partial_n \mathbf{n}_l,\mathbf{n}_k\rangle$ are connection coefficients,  $\mathbf{p}_{\perp}=p_{\perp}^k\mathbf{n}_{k}$, and $\langle \mathbf{n}_k,\mathbf{n}_l \rangle=\delta_{kl}$ due to the orthonormality condition. Eq. \ref{eq:parr_p_slow_relaxation} implies that $\tau dn/dt$ is of order $\epsilon$, so that Eq. \ref{eq:perp_p_fast_relaxation} relaxes adiabatically to $p_{\perp}^k=\epsilon  \langle \mathbf{F}(\mathbf{p}^*(\mathbf{m})) , \mathbf{n}_k\rangle/\lambda_k(\mathbf{m})$.
Hence, the projected dynamic equation \ref{eq:parr_p_slow_relaxation} at the lowest order in $\epsilon$, reduces to:
\begin{align}
g_{mn} \tau \frac{ dn}{dt}= \epsilon \langle F(\mathbf{p}^*(\mathbf{m})) , \mathbf{e}_m\rangle~,
\end{align}
which corresponds to a slow dynamics on the manifold mapped by coordinates $\mathbf{m}$.

This gives explicitly, removing the star notation for simplicity:
\begin{align}
g_{mn} \frac{dn}{dt} =&\int_{\mathcal{V}} dV (\partial_m p_{\alpha})[- v_{\gamma} \partial_{\gamma} p_{\alpha} -\omega_{\alpha\beta} p_{\beta}\nonumber\\
& + \nu [v_{\alpha\beta} p_{\beta} -p_{\gamma} p_{\beta}v_{\gamma\beta} p_{\alpha}]]\nonumber\\
=&\int_{\mathcal{V}} dV (\partial_m p_{\alpha})[- v_{\gamma} \partial_{\gamma} p_{\alpha} -\omega_{\alpha\beta} p_{\beta}+ \nu v_{\alpha\beta} p_{\beta} ]~,
\end{align}
where we used in the second line  $(\partial_m p_{\alpha})p_{\alpha}=0$ due to the fact that  $\mathbf{p}$ has norm $1$, and where the integral is performed on a spherical domain $\mathcal{V}$ of radius $R$.

\subsection{Projection on affine transformations}
\label{appendix:projection_affine}

Here we discuss the reduction of the projected dynamics of M\"obius transformations $\mathbf{m}=\{a,b,c\}$ and $d=1$ to the subspace $\tilde{\mathbf{m}}=\{a,b\}$ with $b$ real.

In the following, we denote $\mathcal{M}$ an arbitrary M\"obius transformation and $\tilde{\mathcal{M}}$ an affine M\"obius transformation with real constant coefficient. Following appendix \ref{subsec:mapping_by_rotations}, a unique decomposition gives $\mathcal{M}=\mathcal{R}[\tilde{\mathcal{M}}]$ with $\mathcal{R}$ a rotation (Eq. \ref{eq:Moebius_decomposition}).

We now consider a dynamical evolution of the M\"obius transformation $\mathcal{M}(t)$, with the mapping $\mathcal{M}(t+dt)=\mathcal{M}(t) +dt \phi(\mathcal{M}(t))$. Decomposing $\mathcal{M}(t)$ and $\mathcal{M}(t+dt)$ into a rotation and an affine M\"obius transformation with real constant coefficient, the dynamics relating $\mathcal{M}$ and  $\tilde{\mathcal{M}}$ can be written:
\[
\begin{tikzcd}
\tilde{\mathcal{M}}(t) \arrow[rightarrow]{r}{\tilde{\phi}} \arrow{d}{\mathcal{R}(t)} &\tilde{\mathcal{M}}(t+dt) \arrow{d}{\mathcal{R}(t+dt)}\\
\mathcal{M}(t) \arrow[rightarrow]{r}{\phi}& \mathcal{M}(t+dt)
\end{tikzcd}
\]
such that:
\begin{align}
\label{eq:Moebius_decomposition_evolution}
\mathcal{M}(t+dt)=&\mathcal{R}(t+dt)[\tilde{\mathcal{M}}(t)+dt \tilde{\phi}(\tilde{\mathcal{M}}(t))]\nonumber\\
=&\mathcal{R}(t)[\tilde{\mathcal{M}}(t)] + dt  \phi(\mathcal{R}(t)[\tilde{\mathcal{M}}(t)] )~.
\end{align}
We now evaluate $\tilde{\phi}$. The relation $\mathcal{M}(t)=\mathcal{R}(t)[\tilde{\mathcal{M}}(t)]$ takes the form of a matrix product (Eq. \ref{eq:rotation_product_matrix}):
\begin{align}
M(t)=\Xi(t) R(t) \tilde{M}(t) R^{-1}(t)~,
\end{align}
where $\Xi(t)$ is a rescaling factor that conserves matrices with $d=1$, where a rotation matrix $R(t)$ of SU(2) (Eq. \ref{eq:rotation_matrix}) is associated to the rotation operation $\mathcal{R}(t)$ and where a matrix $M(t)$ is associated to the M\"obius transformation $\mathcal{M}(t)$ such that:
\begin{align}
M(t)= \left(\begin{array}{cc}a(t) & b(t)\\c(t) & 1\end{array}\right)~.
\end{align}

 Eq. \ref{eq:Moebius_decomposition_evolution} then translates into:
\begin{align}
M(t+dt)=& \Xi(t+dt)R(t+dt) (\tilde{{M}}(t)+dt \tilde{\phi}(\tilde{{M}}(t)) )\nonumber\\
&\times R^{-1}(t+dt)\nonumber\\
=&M(t)+ dt  \phi (\Xi(t) {R} \tilde{M} R^{-1}(t) )~.
\end{align}
 The time derivatives of $R(t)$ and $\Xi(t)$ can be written:
\begin{align}
\frac{dR}{dt}=&R \omega~, \quad \omega= \left(\begin{array}{cc}
\omega_1 & \omega_2 \\
-\bar{\omega_2} & \bar{\omega_1}\end{array}\right)\\
\frac{d\Xi}{dt}=&\Xi \xi~,
\end{align}
where $\omega_1$ is pure imaginary, $\omega_2 $ is complex, and the matrix $\omega$ is traceless.
Using these relations, one then obtains:
\begin{align}
\frac{dM}{dt} &=\Xi R \omega \tilde{ M}R^{-1} -\Xi R \tilde{M} \omega R^{-1} +\Xi R \tilde{\phi}(\tilde{M}) R^{-1} \nonumber\\
&+ \Xi \xi R\tilde{M}R^{-1}\nonumber\\
&=\phi(\Xi  R \tilde{M} R^{-1})~,
\end{align}
where the $t$ dependence is now implicit.
Invariance by rotation of the defect dynamics implies:
\[
\begin{tikzcd}
\tilde{\mathcal{M}}(t) \arrow[rightarrow]{r}{\phi} \arrow{d}{\mathcal{R}(t)} &\tilde{\mathcal{M}}(t) + dt \phi(\tilde{\mathcal{M}}(t)) \arrow{d}{\mathcal{R}(t)}\\
\mathcal{M}(t) \arrow[rightarrow]{r}{\phi}&\mathcal{M}(t)+dt \phi(\mathcal{M}(t) )
\end{tikzcd}
\]
which gives, following the same procedure as above:
\begin{align}
\phi(\Xi  R \tilde{M} R^{-1}) = \Xi  R \phi(\tilde{M}) R^{-1}+\Xi \xi_R R \tilde{M} R^{-1}~,
\end{align}
where $\xi_R=-\Xi[ R \phi(\tilde{M})R^{-1}]_{2,2}$. Here $[.]_{2,2}$ denotes a matrix component; this condition ensures that application of $\mathcal{R}(t)$ to $\tilde{\mathcal{M}}(t)+dt \phi(\tilde{\mathcal{M}}(t))$ preserves $d=1$. 
Overall, one obtains:
\begin{align}
 \tilde{\phi}(\tilde{M}) = \phi(\tilde{M}) - \omega \tilde{M} + \tilde{M} \omega -\xi_{\rm tot} \tilde{M} ~,
\end{align}
with $\xi_{\rm tot}=\xi -\xi_R$.
Therefore, the dynamics on affine M\"obius transformations with real constant coefficient $\tilde{M}$ can be inferred from the full dynamics $\phi$, through correction by a term $- \omega \tilde{M} + \tilde{M} \omega -\xi_{\rm tot} \tilde{M} $. Comparing with Eq. \ref{eq:infinitesimal_rotation_decomposition} in Appendix \ref{appendix:infinitesimal_rot} gives expressions for $ \tilde{\phi}(\tilde{M}) $ and the associated corotational derivatives, for $a \neq 1$:
\begin{align}
D_t a=&\frac{da}{dt}   -\frac{b_0(1+a)}{1-a} \frac{d c}{dt} ~,\\
D_t  b_0=&\Re\left[\frac{d b}{dt}-\frac{b_0^2}{1-a}\frac{dc}{dt}-\frac{1-a}{1-\bar{a}}\overline{\frac{d c}{dt}} \right]~,
\end{align}
as well as expressions for the components of $\omega$ and $\xi_{\rm tot}$:
\begin{align}
\omega_1=&\frac{i}{2 b_0 } \Im\left[ \frac{db}{dt} - \frac{b_0^2-1+\bar{a}}{1-a}\frac{dc}{dt} \right]~,\\
\omega_2=&\frac{1}{1-\overline{a}} \overline{\frac{d c}{dt}}~, \\
\xi_{\rm tot}&= \frac{b_0}{1-a} \frac{dc}{dt}~,
\end{align}
where we have set $dd/dt=0$, as we consider the dynamics over M\"obius transformations for which $c$ can be non zero, but always $d=1$. For $b_0=0$, $\omega_2$ exists but $\omega_1$ is unspecified, as any rotation around the $\mathbf{e}_z$ axis preserves the axisymmetric defect.

The three-dimensional angular velocity vector corresponding to $\omega_1$, $\omega_2$ is $\boldsymbol{\Omega}^p$ defined by:
\begin{align}
\boldsymbol{\Omega}^p=2  ( \Im(\omega_2), - \Re(\omega_2), \Im(\omega_1)),
\end{align}
in agreement with Eq. \ref{eq:infinitesimal_rotation_connection}.

\section{Dynamics of projected equations}
\label{appendix:dynamic_projected}

\subsection{Explicit form for dynamic equations}
Taking into account that $\mathbf{p}$ does not depend on $r$, Eq. \ref{eq:projected_dynamics} can be rewritten:
\begin{align}
\label{eq_specialized_dndt}
\bar{g}_{mn} \frac{dn}{dt} 
=&-\int_{\mathcal{S}} d\Omega (\partial_m p_{\alpha})\left[ \left\langle \frac{v_{\theta}}{r}\right\rangle_r \partial_{\theta} p_{\alpha} + \frac{1}{\sin\theta} \left\langle \frac{v_{\phi}}{r}\right\rangle_r  \partial_{\phi} p_{\alpha} \right]\nonumber\\
&-\int_{\mathcal{S}} d\Omega  [ \langle  \omega_{r\theta }  \rangle_r ((\partial_m p_{r})    p_{\theta} -(\partial_m p_{\theta})   p_{r}  ) \nonumber\\
&\hspace{1cm} + \langle   \omega_{r\phi }\rangle_r  (   (\partial_m p_{r})  p_{\phi} - (\partial_m p_{\phi})  p_{r} )\nonumber\\
& \hspace{1cm} + \langle    \omega_{\theta \phi }\rangle_r ( (\partial_m p_{\theta}) p_{\phi} -(\partial_m p_{\phi}) p_{\theta} )  ]\nonumber\\
&+ \nu \int_{\mathcal{S}} d\Omega [\langle v_{\alpha\beta} \rangle_r (\partial_m p_{\alpha})  p_{\beta} ]~,\\
\bar{g}_{mn}=& \int_{\mathcal{S}} d\Omega  (\partial_m \mathbf{p})\cdot (\partial_n \mathbf{p})~,
\end{align}
with the averaging operator $\langle f\rangle_r = \frac{\int_0^{R} dr r^2 f}{\int_0^{R} dr r^2}= \frac{3}{R^3} \int_0^{R} dr r^2 f$, $\mathcal{S}$ denotes the unit sphere and $d\Omega =\sin\theta d\theta d\phi$.

Using the solution for the flow Eq. \ref{eq:flow_solution}, one obtains:
 \begin{align}
 \label{eq:average_flow_v_over_r}
\left\langle\frac{\mathbf{v}}{r}\right\rangle_r =& \frac{\zeta}{\eta} \sum_{\ell,m} \left[\frac{\ell}{(\ell+1)(\ell+3)^2} f_{\ell m}^{a,r} Y_{\ell m} \mathbf{e}_r\right.\nonumber\\
&\left.+\frac{1}{(\ell+2)^2} f_{\ell m}^{a,2} \boldsymbol{\phi}_{\ell m}\right]~,
\end{align}
and
\begin{align}
\langle \omega_{r\theta}\rangle_r =&-\frac{1}{2} \frac{\zeta}{\eta} \sum_{\ell, m}[\frac{ \ell }{ (\ell+1) (\ell+3)^2} f^{a,r}_{\ell m}\partial_{\theta} Y_{\ell m}\nonumber\\
&-\frac{ 1}{ (\ell+2)^2} f_{\ell m}^{a,2}\frac{\partial_{\phi}Y_{\ell m}}{\sin\theta}]~,\\
\langle\omega_{r\phi}\rangle_r=&-\frac{1}{2} \frac{\zeta}{\eta}  \sum_{\ell, m}[ \frac{ \ell }{ (\ell+1) (\ell+3)^2} f^{a,r}_{\ell m} \frac{\partial_{\phi}Y_{\ell m}}{\sin\theta}\nonumber\\
&
+\frac{ 1}{ (\ell+2)^2} f_{\ell m}^{a,2}\partial_{\theta} Y_{\ell m}]~,\\
\langle\omega_{\theta\phi}\rangle_r
=&-\frac{1}{2} \frac{\zeta}{\eta} \sum_{\ell, m} \frac{ \ell(\ell+1) }{(\ell+2)^2} f_{\ell m}^{a,2} Y_{\ell m}  ~,
\end{align}
and
\begin{align}
\langle v_{rr}\rangle_r =&\frac{\zeta}{\eta}  \sum_{\ell, m} \frac{ -2\ell }{(\ell +1) (\ell +3)^2} f_{\ell m}^{a,r} Y_{\ell m}~,\\
\langle v_{r\theta}\rangle_r =&\frac{\zeta}{\eta} \frac{ 3}{2}\sum_{\ell m} [\frac{ \ell}{3 (\ell+1) (\ell+3)^2} f_{\ell m}^{a,r} \partial_{\theta} Y_{\ell m}\nonumber\\
&
+\frac{f^{a,2}_{\ell m}}{(\ell+2)^2}\frac{ \partial_{\phi} Y_{\ell m} }{\sin\theta}]~,\\
\langle v_{r\phi}\rangle_r =&\frac{\zeta}{\eta} \frac{ 3}{2}\sum_{\ell, m} [\frac{ \ell}{3 (\ell+1) (\ell+3)^2} f_{\ell m}^{a,r}\frac{ \partial_{\phi} Y_{\ell m} }{\sin\theta}\nonumber\\
&-\frac{f^{a,2}_{\ell m}}{(\ell+2)^2}\partial_{\theta} Y_{\ell m}]~,\\
\langle v_{\theta\theta}\rangle_r=&\frac{\zeta}{\eta} \sum_{\ell,m}[\frac{ \ell }{ (\ell +1) (\ell +3)^2} f_{\ell m}^{a,r}Y_{\ell m}\nonumber\\
&- \frac{1}{ (\ell+2)^2}f_{\ell m}^{a,2} \partial_{\theta} \left(\frac{ \partial_{\phi} Y_{\ell m} }{\sin\theta}\right)]~,\\
\langle v_{\theta\phi}\rangle_r =&- \frac{\zeta}{\eta} \sum_{\ell, m} \frac{1}{2(\ell+2)^2}f_{\ell m}^{a,2}\nonumber\\
&\times \left(\frac{\partial_{\phi}^2 Y_{\ell m}}{\sin^2\theta}- \partial_{\theta}^2 Y_{\ell m}+\cot\theta \partial_{\theta} Y_{\ell m}\right) \label{eq:average_v_theta_phi}~,
\end{align}
and $\langle v_{\phi\phi}\rangle_r = -\langle v_{\theta\theta}\rangle_r - \langle v_{rr} \rangle_r$, and where the sums over $\ell, m$ are taken for $\ell\geq 0$ and $-\ell \leq m\leq \ell$. 

The dynamical equations for $m=a_0$, $\phi_0$, $b_0$, $\Im(b)$, $\Re(c)$, $\Im(c)$ at given values of $a_0$, $\phi_0$, $b_0$ are obtained by evaluating $\mathbf{p}$ with Eq. \ref{eq:explicit_Moebius_polar}, calculating the vector field $f^a_{\alpha}=\partial_{\beta}q_{\alpha\beta}$ and performing its projection on vectorial spherical harmonics (Eqs. \ref{eq:projection_fa_r}-\ref{eq:projection_fa_phi}), calculating the average components associated to the flows Eq. \ref{eq:average_flow_v_over_r}-\ref{eq:average_v_theta_phi} and plugging the result in Eq. \ref{eq_specialized_dndt}.

\subsection{Hedgehog stability}
\label{appendix:hedgehog_stability}

In the case of the radial hedgehog $a_0=1$, $\phi_0=b_0=0$, the flow vanishes identically, and the radial hedgehog is a fixed point of the dynamics. Performing an expansion around that point in $\delta a_0$, $b_0$, $\phi_0$ with $a_0=1+\delta a_0$, one finds:
\begin{align}
\tau_p \frac{d \delta a_0}{dt}=&\frac{1- \nu }{32} \delta a_0~,\nonumber \\
\tau_p\frac{d\phi_0}{dt}=&-\frac{1+\nu}{2}\phi_0~,\nonumber\\
\tau_p\frac{d b_0}{dt} =&-\frac{15+17 \nu}{64}   b_0~, \nonumber\\
\tau_p\frac{dc_r}{dt} =&
\frac{17+15\nu}{64} b_0 ~,\nonumber\\
\tau_p\frac{dc_i}{dt}=&0~,
\end{align}
with $\tau_p = \eta/\zeta$, $c_r$ and $c_i$ are the real and imaginary parts of $c$.
This result is obtained through an expansion of $\mathbf{f}_a$ in a limited number of vectorial spherical harmonics ($\ell \leq 1$), sufficient to obtain the result at this order in an expansion in $\delta a_0$, $b_0$, $\phi_0$.
We then evaluate the corotational change of $a$ and $b_0$ (Eqs. \ref{dynamic_equation_a}-\ref{dynamic_equation_b0}), to obtain:
\begin{align}
\tau_p D_t \delta a_0 =&\left[-A_\nu  +  \frac{  b_0^2}{\delta a_0^2+\phi_0^2} (B_\nu-A_{\nu} ) \right]\delta a_0~,\\
\tau_p D_t \phi_0 =&\left[-B_\nu- \frac{b_0^2 }{\delta a_0^2+\phi_0^2}   (B_\nu-A_{\nu} ) \right]\phi_0~,\\
\tau_p D_t  b_0=&\left[-B_\nu+\frac{\phi_0^2}{\delta a_0^2+\phi_0^2}   (B_\nu-A_{\nu} ) \right] b_0~,
\end{align}
with $A_\nu=\frac{\nu-1}{32}$, $B_\nu=\frac{1+\nu}{2}$. We then perform the following change of variables:
\begin{align}
a_x=1+a_H\cos\psi_H~,
a_y=a_H\sin\psi_H~,
b_H=\frac{b_0}{a_H}~,
\end{align}
to obtain:
\begin{align}
\tau_p \frac{D a_H}{Dt} &= -\left[ (A_\nu \cos^2\psi_H + B_\nu \sin^2\psi_H)\right.\nonumber\\ 
&\left.- (B_\nu-A_\nu) b_H^2 \cos(2\psi_H) \right]a_H  ~,\nonumber\\
\tau_p\frac{D\psi_H}{Dt} &= -\frac{1}{2} (B_\nu-A_\nu) \sin(2\psi_H) (1 + 2 b_H^2)~,\nonumber \\
\tau_p\frac{D b_H}{Dt} &=  -(B_\nu-A_\nu)  \cos(2\psi_H)b_H (1 + b_H^2)~.
\end{align}
Thanks to the change of variable, the system for $\psi_H$, $b_H$ is autonomous.

We first discuss the contractile case, $\tau_p>0$. For $\nu>1$, $B_\nu>A_\nu>0$ and $\psi_H$, $b_H$ converge towards $\psi_H=0,\pi$ and $b_H=0$. On long-time scales $a_H$ then relaxes exponentially as $a_H\sim e^{-A_\nu t/\tau_p}$ and the hedgehog is stable.

 For $-17/15<\nu<1$, $B_\nu>A_\nu$ and $A_\nu<0$; $\psi_H$, $b_H$ still converge towards $\psi_H=0,\pi$ and $b_H=0$ but $a_H$ increases exponentially as $a_H\sim e^{-A_\nu t/\tau_p}$; the hedgehog is unstable. 
 
 For $\nu<-17/15$, $B_\nu<A_\nu<0$ and $B_\nu-A_\nu<0$; $\psi_H$, $b_H$ converge towards $\psi_H=\pm \pi/2$ and $b_H=0$. On long time scales, $a_H$ increases exponentially as $a_H\sim e^{-B_\nu t/\tau_p}$; the hedgehog is unstable.

 We now discuss the extensile case, $\tau_p<0$. For $\nu<-17/15$, $B_\nu<A_\nu<0$  and $\psi_H$, $b_H$ converge towards $\psi_H=0,\pi$ and $b_H=0$. $a_H$ relaxes exponentially as $\sim e^{A_\nu t/|\tau_p|}$.
 
 For $-17/15<\nu<-1$, $0>B_\nu>A_\nu$; $\psi_H$, $b_H$ converge towards $\psi_H=\pm \pi/2$ and $b_H=0$. On long time scales, $a_H$ relaxes exponentially as $e^{B_\nu t/|\tau_p|}$.
 
 For $\nu>-1$, $B_\nu>0$ and $B_\nu>A_\nu$; $\psi_H$, $b_H$ still converge towards $\psi_H=\pm \pi/2$ and $b_H=0$. On long time scales, $a_H$ increases exponentially as $e^{B_\nu t/|\tau_p|}$; the hedgehog is unstable.
 
 Overall, the hedgehog is stable in the contractile case for $\nu>1$, and stable in the extensile case for $\nu<-1$. 

\subsection{Hyperbolic hedgehog stability}
\label{app:hyperbolic_hedgehog_stability}
Expanding around the hyperbolic hedgehog, one finds that including vectorial spherical harmonics up to $\ell=5$ is sufficient. The linearized dynamical equations around the fixed point, $a_0=1+\delta a_0$, $\phi_0=\pi+\delta \phi_0$ are given by
\begin{align}
\tau_p D_t \delta a_0 =&\left(\frac{3089 \nu }{4225760}-\frac{97}{28000}\right)\delta a_0~,\\
\tau_p D_t \delta \phi_0 =&\left(-\frac{1658507 \nu }{9003750}-\frac{249}{1250}\right)\delta \phi_0~,\\
\tau_p D_t b_0=&\frac{3520209-3071543 \nu }{316932000}b_0~.
\end{align}
In the contractile case, the hyperbolic hedgehog is stable for 
\begin{align}
\frac{3520209}{3071543}<\nu<\frac{365981}{77225}~,
\end{align}
corresponding roughly to $1.15<\nu<4.7$. In the extensile case, the hyperbolic hedgehog is always unstable.

\subsection{Fixed points on the unit circle $a_0=1$, $b_0=0$}
\label{app:fixed_point_circle}
The unit circle is invariant under the dynamics of $a_0$ and $b_0$ ($D_t a_0=D_t b_0=0$) and therefore the dynamics on the circle is described by the evolution of $\phi_0$. One finds
\begin{align}
\tau_p D_t \phi_0 =&
-\frac{1}{9003750}\sin \phi_0 (1051638+365306 \nu \nonumber\\
&+1311 (1257 \nu + 2401) \cos \phi_0\nonumber\\
&+6 (176063 \nu + 50421) \cos 2 \phi_0 \nonumber\\
&+1432264 \nu  \cos 3 \phi_0 )~,
\end{align}
where an expansion in modes up to $\ell=4$ is sufficient to obtain the flow.
\subsection{Fixed points numerical search}
\label{app:Numerical_search}

To identify fixed points, we first numerically integrate the dynamic equations of evolution of $a$, $b_0$ (Eqs. \ref{dynamic_equation_a}-\ref{dynamic_equation_b0}) for a set of $\sim 50$ initial conditions of $a(t=0)$, $b_0(t=0)$ and various values of $\nu$. Initial values of $a$ are chosen such that $|a|<1$, initial values of $b_0$ are taken between $0$ and $2$ and initial values of $\nu$ are taken between $-5$ and $5$. 

The values of $a(t=t_{\rm max}) $, $b_0(t=t_{\rm max})$ obtained after numerical integration during a time $t_{\rm max}$ are then recorded.

These values are used as seeds to iterate a root finding algorithm as $\nu$ is varied, generating branches of solutions by a natural continuation method. Stability is tested by calculating the eigenvalues of the numerically approximated Jacobian matrix at fixed points. For each fixed point, an error magnitude is estimated by comparing the values of $Da/Dt$, $Db_0/Dt$ for $\ell_{max}=40$ and $\ell_{max}=50$ and retaining fixed points below a threshold value of the error. Fixed points with a large value of $\kappa$ with $\kappa+1/\kappa=(1+a_0^2+b_0^2)/a_0$ are also excluded.

\bibliographystyle{unsrt}
\bibliography{main}

\end{document}